\pdfoutput=1
\PassOptionsToPackage{svgnames}{xcolor}
\documentclass{SciPost}

\hypersetup{
    colorlinks,
    linkcolor={red!50!black},
    citecolor={blue!50!black},
    urlcolor={blue!80!black},
    linktocpage,
    breaklinks=true
}

\usepackage[bitstream-charter]{mathdesign}
\DeclareSymbolFont{usualmathcal}{OMS}{cmsy}{m}{n}
\DeclareSymbolFontAlphabet{\mathcal}{usualmathcal}

\fancypagestyle{SPstyle}{
\fancyhf{}
\lhead{\colorbox{scipostblue}{\bf \color{white} ~SciPost Physics Proceedings }}
\rhead{{\bf \color{scipostdeepblue} ~Submission }}

\fancyfoot[C]{\textbf{\thepage}}
}

\usepackage{amsthm}
\usepackage{mathtools}
\numberwithin{equation}{section}
\usepackage{slashed}
\usepackage{colortbl}
\definecolor{lightgray}{gray}{0.9}
\definecolor{xgray}{gray}{0.8}
\colorlet{conjcolor}{blue!5!white}
\usepackage{tikz-cd}
\usetikzlibrary{arrows.meta}
\usepackage{mathrsfs}
\usepackage{enumitem}
\usepackage{stmaryrd}
\usepackage{leftindex}

\newcommand{\ie}{\begin{equation}\begin{aligned}}
		\newcommand{\fe}{\end{aligned}\end{equation}}

\usepackage{xparse}
\usepackage{calc}
\usepackage{tikz}
\usetikzlibrary{calc}

\makeatletter

\NewDocumentCommand{\DrawBoxWide}{s O{}}{%
	\tikz[overlay,remember picture]{
		\IfBooleanTF{#1}{%
			\coordinate (RightPoint) at ($(left |- right)+(\linewidth-\labelsep-\labelwidth,0.0)$);
		}{%
			\coordinate (RightPoint) at (right.east);
		}%
		\draw[red,#2]
		($(left)+(-\labelwidth,0.9em)$) rectangle
		($(RightPoint)+(0.2em,-0.3em)$);}
}

\makeatother

\theoremstyle{plain}
\newtheorem{defn}[equation]{Definition}

\newtheorem{prop}[equation]{Proposition}

\newtheorem{fact}[equation]{Fact}
\newtheorem{const}[equation]{Construction}
\newtheorem*{const*}{Construction}

\def\PhysicsFact{Physics Assumption}

\newtheorem{fact?}[equation]{Fact?}
\newtheorem{cor}[equation]{Corollary}

\newtheorem{lem}[equation]{Lemma}

\newtheorem{claim?}[equation]{Claim?}

\newtheorem*{constA}{Construction A}
\newtheorem*{thmB}{Theorem B}

\theoremstyle{remark}
\newtheorem{physint}[equation]{Physical interpretation}
\newtheorem{rem}[equation]{Remark}
\newtheorem{ex}[equation]{Example}

\newtheorem{notation}[equation]{Notation}

\usepackage[many]{tcolorbox}

\tcbset{
	breakable,
	colback=conjcolor,
	boxrule=-1pt,
	boxsep=1pt,
	left=2pt,right=2pt,top=2pt,bottom=2pt,
	oversize=2pt,
	sharp corners,
	before skip=\topsep,
	after skip=\topsep,
}
\tcolorboxenvironment{proofc}{}
\tcolorboxenvironment{defnc}{}
\tcolorboxenvironment{propc}{}
\tcolorboxenvironment{thmc}{}
\tcolorboxenvironment{corc}{}
\tcolorboxenvironment{conjc}{}

\let\oldendrem\endrem
\def\endrem{\hfill {$\lrcorner$} \oldendrem}

\def\Hom{\mathrm{Hom}}

\def\tr{\mathop{\mathrm{tr}}}

\def\TJF{\mathrm{TJF}}

\def\TMF{\mathrm{TMF}}

\def\Z{\mathbb{Z}}

\def\MSpin{\mathrm{MSpin}}

\def\Q{\mathbb{Q}}
\def\R{\mathbb{R}}

\def\tr{\mathrm{tr}}

\def\Tw{\mathrm{Tw}}

\def\res{\mathrm{res}}

\def\C{\mathbb{C}}

\def\pr{\mathrm{pr}}

\def\cN{\mathcal{N}}
\def\Sym{\mathrm{Sym}}

\def\fib{\mathrm{fib}}

\def\cO{\mathcal{O}}

\def\cG{\mathcal{G}}

\def\bT{\mathbb{T}}

\def\cE{\mathcal{E}}

\def\bfB{\mathbf{B}}

\def\Stab{\mathrm{Stab}}
\newcommand{\StabGep}{\Stab_{\mathrm{Gep}}}

\def\tw{\mathrm{tw}}
\def\diag{\mathrm{diag}}
\def\Utw{\frac{x^2}{2}}
\def\sgn{\mathop{\mathrm{sgn}}\nolimits}
\def\cT{\mathcal{T}}

\def\Nfourone{{\mathcal{N} = (4,1)}}
\def\Ntwoone{{\mathcal{N} = (2,1)}}

\let\oldtext\text
\def\text#1{\oldtext{\upshape\mdseries #1}}

\DeclareSymbolFont{yhlargesymbols}{OMX}{yhex}{m}{n} \DeclareMathAccent{\reallywidehat}{\mathord}{yhlargesymbols}{"62}

\DeclareFontFamily{U}{mathx}{}
\DeclareFontShape{U}{mathx}{m}{n}{<-> mathx10}{}
\DeclareSymbolFont{mathx}{U}{mathx}{m}{n}
\DeclareMathAccent{\widehat}{0}{mathx}{"70}
\DeclareMathAccent{\widecheck}{0}{mathx}{"71}

\let\hat\widehat
\let\tilde\widetilde

\let\oldwidehat\widehat
\def\widehat#1{\oldwidehat{#1}{}}

\tikzset{circ/.style = {fill, circle, inner sep = 0, minimum size = 3}}

\newcounter{eta}
\newcounter{nu}

\usetikzlibrary{decorations.pathreplacing}

\begin{document}

\pagestyle{SPstyle}
\setlength{\emergencystretch}{5em}

\begin{center}{\Large \textbf{\color{scipostdeepblue}{
Dual symmetries in equivariant TMF\\ and the symmetries of Gepner models\\
}}}\end{center}

\begin{center}\textbf{
Hirosi Ooguri\textsuperscript{1,2$\dagger$} and
Mayuko Yamashita\textsuperscript{3,4$\star$}
}\end{center}

\begin{center}
{\bf 1} Walter Burke Institute for Theoretical Physics \& Leinweber Forum for Theoretical Physics \\ California Institute of Technology, Pasadena, CA 91125, USA
\\
{\bf 2} Kavli Institute for the Physics and Mathematics of the Universe (WPI) \\ University of Tokyo, Kashiwa 277-8583, Japan
\\
{\bf 3} Perimeter Institute for Theoretical Physics, Waterloo, Ontario, Canada
\\
{\bf 4} Fundamental Quantum Science Program (FQSP), TRIP Headquarters, RIKEN \\ Wako, Saitama 351-0198, Japan
\\[\baselineskip]
$\dagger$ \href{mailto:ooguri@caltech.edu}{\small ooguri@caltech.edu}, 
$\star$ \href{mailto:myamashita@perimeterinstitute.ca}{\small myamashita@perimeterinstitute.ca}
\end{center}

\definecolor{palegray}{gray}{0.95}
\begin{center}
\colorbox{palegray}{
  \begin{tabular}{ll}
 \hspace{-11pt} \begin{minipage}{0.18\textwidth}
    \includegraphics[width=28mm]{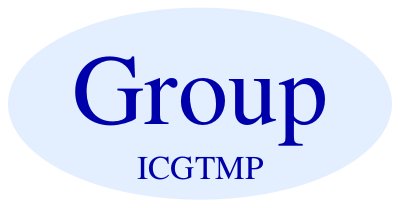}
  \end{minipage}
  &
  \begin{minipage}{0.75\textwidth}
    \begin{center}
    {\it 36th International Colloquium on Group Theoretical Methods in Physics}\\
    {\it Valladolid, 13-17 July 2026} \\
    \doi{10.21468/SciPostPhysProc.?}\\
    \end{center}
  \end{minipage}
\end{tabular}
}
\end{center}

\section*{\color{scipostdeepblue}{Abstract}}
\textbf{\boldmath{%
We realize Gepner models as elements of twisted equivariant topological modular forms, genuinely equivariant under their symmetry groups preserving $\cN=(2,1)$ and, for K3 Gepner models, $\cN=(4,1)$ supersymmetry. The key input is the dual symmetry in $\TMF$, from ongoing joint work of the second author with D.~Gepner, which refines gauging and keeps track of the quantum symmetry and its anomaly. For the K3 Gepner models $(1)^6\sslash C_3$ and $(2)^4\sslash C_4$, these groups are the full stabilizers.
}}

\vspace{\baselineskip}

\noindent\textcolor{white!90!black}{%
\fbox{\parbox{0.975\linewidth}{%
\textcolor{white!40!black}{\begin{tabular}{lr}%
  \begin{minipage}{0.6\textwidth}%
    {\small Copyright attribution to authors. \newline
    This work is a submission to SciPost Phys. Proc. \newline
    License information to appear upon publication. \newline
    Publication information to appear upon publication.}
  \end{minipage} & \begin{minipage}{0.4\textwidth}
    {\small Received Date \newline Accepted Date \newline Published Date}%
  \end{minipage}
\end{tabular}}
}}
}

\vspace{10pt}
\noindent\rule{\textwidth}{1pt}
\setcounter{tocdepth}{2}
\tableofcontents
\noindent\rule{\textwidth}{1pt}
\vspace{10pt}

\section{Introduction}\label{sec_intro}

This article is a contribution to the proceedings of the 36th International Colloquium on Group Theoretical Methods in Physics (Group36), Valladolid, July 2026. It is based on the plenary talk ``Symmetries in quantum field theories and in stable homotopy theory'' by the second author. The talk centered on the dual symmetry in $\TMF$, which is ongoing joint work of the second author with David Gepner \cite{gepner-yamashita-dual}. We use this opportunity to present an application of this duality, to the symmetries of Gepner models, which originally motivated the whole project and is also of interest in its own right.

In the Segal--Stolz--Teichner program \cite{stolz2011supersymmetric}, two-dimensional $\cN=(0,1)$ supersymmetric quantum field theories are expected to represent classes in the cohomology theory $\TMF$ of topological modular forms. A theory with a symmetry group $G$, whose 't Hooft anomaly is $\alpha$, is expected to define a class in $\alpha$-twisted $G$-equivariant $\TMF$ \cite{gaiotto2019holomorphic, johnson2020topological, lin2024topological}. If this picture is right, the standard constructions of field theories have counterparts as operations in equivariant $\TMF$: products of theories correspond to products of classes, and gauging a non-anomalous finite symmetry to a transfer. This article concerns a subtler operation: the \emph{dual symmetry} which appears after gauging.

\paragraph{Dual symmetry.}
When a two-dimensional theory with a non-anomalous finite abelian symmetry $H$ is gauged, the resulting theory carries a new symmetry, the \emph{quantum} or \emph{dual} symmetry $\widehat H = \Hom(H, U(1))$. It acts on the $h$-twisted sector by $\chi(h)$, and gauging it recovers the original theory \cite{vafa1989quantum, dijkgraaf1989operator, bhardwaj2018finite}. If $H$ sits inside a larger symmetry group $\Gamma$, as a central extension $1 \to H \to \Gamma \to G \to 1$ with class $\kappa$, then the gauged theory has the symmetry $\widehat H \times G$, and its anomaly acquires the mixed term $\langle \hat a \cup \kappa\rangle$ between $\widehat H$ and $G$ \cite{tachikawa2020gauging}. Thus gauging exchanges two pieces of data: an extension class on one side becomes an anomaly on the other. Formally, this is the finite-group analogue of topological T-duality, which exchanges the Chern class of a circle bundle with the $H$-flux \cite{bouwknegt2004tduality, bunke2005topology}.

The first point of this article is that this duality has a counterpart in twisted equivariant $\TMF$ \cite{gepner-yamashita-dual}. For a central extension as above and a twist $\xi$ on $G$, there is an equivalence of $\TMF$-module spectra
\ie \label{eq_intro_duality}
D \colon \TMF^{\Gamma_{\tw = p^*\xi}} \xrightarrow{\ \simeq\ } \TMF^{[\widehat H \times G]_{\tw = \beta_\kappa + \xi}},
\fe
where $\beta_\kappa$ is the twist corresponding to the mixed anomaly $\langle \hat a \cup \kappa\rangle$. Its composite with the restriction to $G \subset \widehat H \times G$ is the transfer along $\Gamma \to G$, so $D$ refines gauging by keeping track of the dual symmetry together with its anomaly.

More generally, gauging relates symmetries through Morita equivalence of fusion categories \cite{bhardwaj2018finite}. Two group-like symmetries $(\Gamma, \alpha)$ and $(\Gamma', \alpha')$, i.e.\ pointed fusion categories $\mathrm{Vec}^\alpha_\Gamma$ and $\mathrm{Vec}^{\alpha'}_{\Gamma'}$, are Morita equivalent exactly when $(\Gamma', \alpha')$ is obtained from $(\Gamma, \alpha)$ by gauging a normal abelian subgroup $H$ on which $\alpha$ is trivial, with a discrete torsion satisfying an invariance condition \cite[Theorem 5.8]{naidu2007categorical}, \cite[Theorem 3.9]{Uri17}.
When $H$ is central, both sides are extensions of a common group $G$, by $H$ with class $\kappa$ and by $\widehat H$ with class $\kappa'$, and in general both carry an anomaly, the mixed anomaly on each side being governed by the extension class on the other. Such dual pairs are classified by maps to a higher orbispace, and the duality of \cite{gepner-yamashita-dual} provides the $\TMF$-counterpart for all of them (Remark~\ref{rem_status_assumptions}). The equivalence \eqref{eq_intro_duality} is the case $\kappa' = 0$, which is the one needed for Gepner models (Section~\ref{sec_dual}).

\paragraph{Symmetries of Gepner models.}\label{prob_K3_moderate}
As an application, we realize the symmetries of Gepner models in equivariant $\TMF$. A Gepner model $(k_1)\cdots(k_M)\sslash C_K$ is obtained from a tensor product of $\cN=2$ minimal models by gauging a diagonal cyclic group $C_K$ \cite{gepner1987exactly, gepner1988spacetime}. Its symmetries visible from the construction form the group $\StabGep^{\Ntwoone} = \widehat{C_K} \times ( P_{\vec k} \rtimes \Pi_{\vec k} )$, consisting of the quantum symmetry, the residual phase symmetries and the permutations of equal-level factors. For the models $(1)^6\sslash C_3$ and $(2)^4\sslash C_4$, which are K3 sigma models, this is the full group of symmetries preserving $\cN=(2,1)$ supersymmetry (Section~\ref{sec_Aut}). The first factor is a dual symmetry. A transfer realizes the gauging, but it sees only $P_{\vec k} \rtimes \Pi_{\vec k}$. The full group, together with its anomaly, is reached only through the duality \eqref{eq_intro_duality}. This is the second point of this article. In the notation of Section~\ref{subsec_general}, we prove:

\begin{constA}
Let $(k_1)\cdots(k_M)\sslash C_K$ be a Gepner model with $\widehat c \in \Z$. The element $\langle (k_1)\cdots(k_M)\sslash C_K\rangle^{\Ntwoone}$ of Construction~\ref{const_Gepner_general} is the image of $(\langle k_1\rangle, \ldots, \langle k_M\rangle)$ along the top row of the commutative diagram
\[
\resizebox{\textwidth}{!}{%
\begin{tikzcd}[ampersand replacement=\&, column sep=1.6em, row sep=2.2em]
\bigotimes_i \TMF^{U(1)_{\tw=k_id_i}} \ar[r, "\scriptstyle \boxtimes_j P_{M_j}"] \&
\TMF^{\Gamma_{\tw=\omega_{\vec k}}} \ar[r, "\scriptstyle D", "\scriptstyle \simeq"'] \ar[d, "\scriptstyle \tr_{p_\varsigma}"'] \&
\TMF^{[\widehat{C_K}\times G]_{\tw=\beta_\kappa + \overline\omega_{\vec k}}} \ar[r, "\scriptstyle \res_\Phi"] \ar[dl, "\scriptstyle \res_s"] \&
\TMF^{[U(1)\times\StabGep^{\Ntwoone}]_{\tw=\tw_{(2,1)}}} \ar[d, "\scriptstyle \res"] \\
\& \TMF^{G_{\tw=\overline\omega_{\vec k}}} \ar[rr, "\scriptstyle \res_\upsilon"] \& \& \TMF^{U(1)_{\tw=\widehat c}}
\end{tikzcd}%
}
\]
Here the first map is the power operations, $D$ is the dual symmetry of Fact~\ref{fact_gauging_duality} for the gauging of the diagonal $C_K$, and $\Phi$ embeds $U(1)\times\StabGep^{\Ntwoone}$. Its restriction to $U(1)$ is the gauged product $\tr_{\varphi_K}\res_{\diag_{\vec m}}(\langle k_1\rangle\boxtimes\cdots\boxtimes\langle k_M\rangle) \in \pi_{2\widehat c}\TJF_{\widehat c}$.
\end{constA}

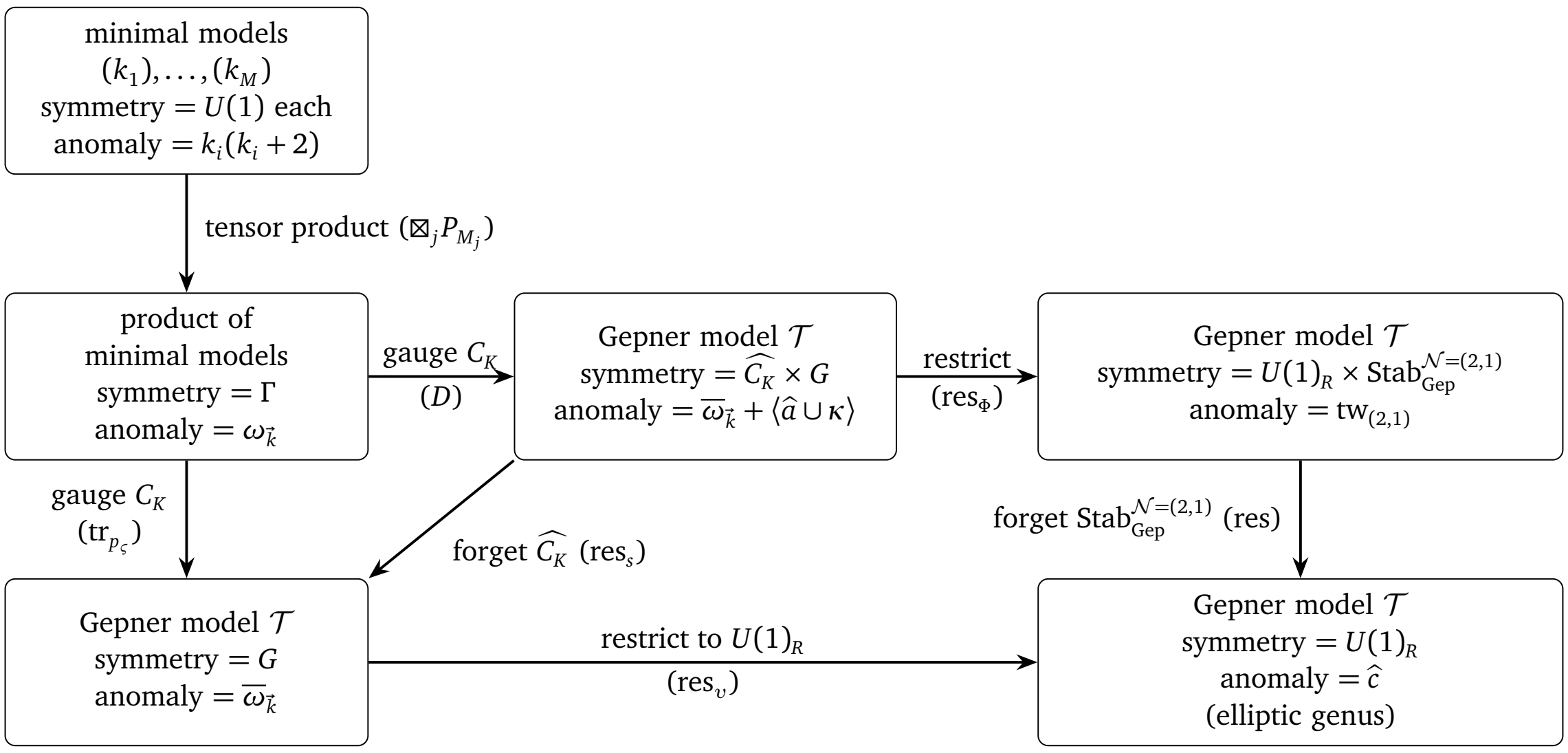
\begin{figure}[ht]
\centering
\resizebox{\textwidth}{!}{%
\begin{tikzpicture}[
  model/.style={draw, rounded corners=3pt, align=center, font=\footnotesize, minimum height=1.75cm, inner sep=3pt},
  arr/.style={-{Stealth[length=2.2mm]}, thick},
  al/.style={font=\footnotesize, align=center, inner sep=2pt}]
\node[model, text width=3.6cm] (MM) at (1.8,0) {minimal models\\ $(k_1), \ldots, (k_M)$\\ \mbox{symmetry $= U(1)$ each}\\ \mbox{anomaly $= k_i(k_i+2)$}};
\node[model, text width=3.6cm] (PR) at (1.8,-3) {product of\\ minimal models\\ \mbox{symmetry $= \Gamma$}\\ \mbox{anomaly $= \omega_{\vec k}$}};
\node[model, text width=3.8cm] (GQ) at (7.25,-3) {Gepner model $\cT$\\ \mbox{symmetry $= \widehat{C_K}\times G$}\\ \mbox{anomaly $= \overline\omega_{\vec k} + \langle\hat a\cup\kappa\rangle$}};
\node[model, text width=5.3cm] (GS) at (13.5,-3) {Gepner model $\cT$\\ \mbox{symmetry $= U(1)_R\times\StabGep^{\Ntwoone}$}\\ \mbox{anomaly $= \tw_{(2,1)}$}};
\node[model, text width=3.6cm] (GG) at (1.8,-6) {Gepner model $\cT$\\ \mbox{symmetry $= G$}\\ \mbox{anomaly $= \overline\omega_{\vec k}$}};
\node[model, text width=5.3cm] (GR) at (13.5,-6) {Gepner model $\cT$\\ \mbox{symmetry $= U(1)_R$}\\ \mbox{anomaly $= \widehat c$}\\ (elliptic genus)};
\draw[arr] (MM.south) -- node[al,right=3pt]{tensor product ($\boxtimes_j P_{M_j}$)} (PR.north);
\draw[arr] (PR.east) -- node[al,above]{gauge $C_K$} node[al,below]{($D$)} (GQ.west);
\draw[arr] (GQ.east) -- node[al,above]{restrict} node[al,below]{($\res_\Phi$)} (GS.west);
\draw[arr] (PR.south) -- node[al,left=3pt]{gauge $C_K$\\ ($\tr_{p_\varsigma}$)} (GG.north);
\draw[arr] (GQ.south west) -- node[al,below right=1pt]{forget $\widehat{C_K}$ ($\res_s$)} (GG.north east);
\draw[arr] (GS.south) -- node[al,left=3pt]{forget $\StabGep^{\Ntwoone}$ ($\res$)} (GR.north);
\draw[arr] (GG.east) -- node[al,above]{restrict to $U(1)_R$} node[al,below]{($\res_\upsilon$)} (GR.west);
\end{tikzpicture}%
}
\caption{The Gepner construction of $\cT = (k_1)\cdots(k_M)\sslash C_K$ in field theory. Each box is a theory with its symmetry group and its anomaly. Each arrow is labeled by an operation on field theories and, in parentheses, by the corresponding map of Construction~A.}\label{fig_Gepner_physics}
\end{figure}

The construction mirrors the Gepner construction of $\cT := (k_1)\cdots(k_M)\sslash C_K$ step by step (Figure~\ref{fig_Gepner_physics}): the figure is the diagram of Construction~A with its first arrow drawn vertically, each arrow labeled by the operation on field theories and by the corresponding map. The bottom-right box corresponds to the elliptic genus of $\cT$, which for $(1)^6\sslash C_3$ is the K3 elliptic genus $2\phi_{0,1}$ (Physical interpretation~\ref{physint_Gepner}).

\paragraph{From $\cN=(2,1)$ to $\cN=(4,1)$.}
For $\widehat c = 2$ the $\cN=2$ algebra enhances to a small $\cN=4$ algebra, whose $SU(2)$ R-symmetry contains $U(1)_R$, and a symmetry preserves $\cN=(4,1)$ supersymmetry when it commutes with this $SU(2)$. In equivariant $\TMF$ this becomes a lifting problem along the restriction from $SU(2)\times\cG$ to $U(1)\times\cG$, solved by Proposition~\ref{prop_lifting}: a twist on $U(1)\times\cG$ which is $2\cdot\Utw$ on $U(1)$ extends to $SU(2)\times\cG$ if and only if it has no mixed anomaly, and then every class lifts uniquely. This is the counterpart of the fact that a symmetry commutes with $SU(2)$ if and only if it fixes the unit spectral-flow operator (Physical interpretation~\ref{physint_lifting}). For Gepner models the mixed anomaly is nontrivial on the quantum symmetry, through the anomaly $\beta_\kappa$ of the dual symmetry (Example~\ref{ex_dual_CK}); so the subgroup to which the class lifts is found only through the duality \eqref{eq_intro_duality}.

\begin{thmB}
Let $(k_1)\cdots(k_M)\sslash C_K$ be a Gepner model with $\widehat c\in\Z$, in the notation of Section~\ref{subsec_general}.
\begin{enumerate}
\item The unique maximal subgroup of $\StabGep^{\Ntwoone}$ having no mixed anomaly with $U(1)$, for the twist $\tw_{(2,1)}$ of Construction~A, is the subgroup $\StabGep^{\cN=(\mathrm{Odake},1)}$ defined by \eqref{eq:Stab-Odake-explicit}. Physically, it is the group of symmetries visible from the Gepner construction which preserve the left-moving Odake algebra.
\item Let $\widehat c = 2$. Then the Odake algebra is the small $\cN=4$ algebra \eqref{eq:Stab41-equals-Odake-K3}, so $\StabGep^{\Nfourone} := \StabGep^{\cN=(\mathrm{Odake},1)}$ is the group of symmetries visible from the Gepner construction which preserve $\cN=(4,1)$ supersymmetry. The restriction of $\langle (k_1)\cdots(k_M)\sslash C_K\rangle^{\Ntwoone}$ to $U(1)\times\StabGep^{\Nfourone}$ lifts uniquely to an element
\[
\langle (k_1)\cdots(k_M)\sslash C_K\rangle^{\Nfourone} \in \pi_0\TMF^{[SU(2)\times\StabGep^{\Nfourone}]_{\tw = 1\boxplus\rho}},
\]
where $\rho := \tw_{(2,1)}|_{\StabGep^{\Nfourone}}$.
\end{enumerate}
For $(1)^6\sslash C_3$ and $(2)^4\sslash C_4$, the groups $\StabGep^{\Ntwoone}$ and $\StabGep^{\Nfourone}$ are the full stabilizers $\Stab^{\Ntwoone}$ and $\Stab^{\Nfourone}$.
\end{thmB}

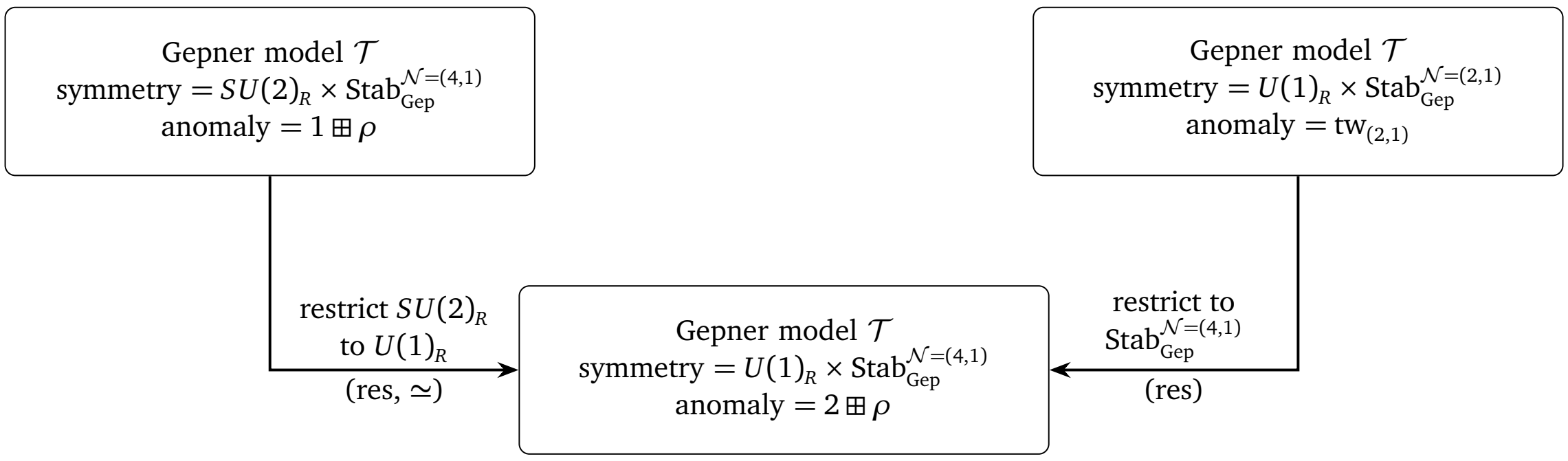
\begin{figure}[ht]
\centering
\resizebox{\textwidth}{!}{%
\begin{tikzpicture}[
  model/.style={draw, rounded corners=3pt, align=center, font=\footnotesize, minimum height=1.75cm, inner sep=3pt},
  arr/.style={-{Stealth[length=2.2mm]}, thick},
  al/.style={font=\footnotesize, align=center, inner sep=2pt}]
\node[model, text width=5.3cm] (SU) at (2.75,0) {Gepner model $\cT$\\ \mbox{symmetry $= SU(2)_R\times\StabGep^{\Nfourone}$}\\ \mbox{anomaly $= 1\boxplus\rho$}};
\node[model, text width=5.3cm] (UT) at (13.45,0) {Gepner model $\cT$\\ \mbox{symmetry $= U(1)_R\times\StabGep^{\Ntwoone}$}\\ \mbox{anomaly $= \tw_{(2,1)}$}};
\node[model, text width=5.3cm] (UF) at (8.1,-2.9) {Gepner model $\cT$\\ \mbox{symmetry $= U(1)_R\times\StabGep^{\Nfourone}$}\\ \mbox{anomaly $= 2\boxplus\rho$}};
\draw[arr] (SU.south) |- node[al,pos=0.75,above]{restrict $SU(2)_R$\\ to $U(1)_R$} node[al,pos=0.75,below]{($\res$, $\simeq$)} (UF.west);
\draw[arr] (UT.south) |- node[al,pos=0.75,above]{restrict to\\ $\StabGep^{\Nfourone}$} node[al,pos=0.75,below]{($\res$)} (UF.east);
\end{tikzpicture}%
}
\caption{The lift of Theorem~B~(2) in field theory, for $\widehat c = 2$. The labels are as in Figure~\ref{fig_Gepner_physics}.}\label{fig_lift_physics}
\end{figure}

The lift of (2) is the diagram
\[
\resizebox{\textwidth}{!}{%
\begin{tikzcd}[ampersand replacement=\&, column sep=1.6em]
\TMF^{[SU(2)\times\StabGep^{\Nfourone}]_{\tw=1\boxplus\rho}} \ar[r, "\scriptstyle \res", "\scriptstyle \simeq"'] \&
\TMF^{[U(1)\times\StabGep^{\Nfourone}]_{\tw=2\boxplus\rho}} \&
\TMF^{[U(1)\times\StabGep^{\Ntwoone}]_{\tw=\tw_{(2,1)}}} \ar[l, "\scriptstyle \res"']
\end{tikzcd}%
}
\]
whose field-theory counterpart is Figure~\ref{fig_lift_physics}.

Item (1) is Construction~\ref{const_Gepner_general}~(2), and item (2) is Construction~\ref{const_Gepner_general}~(3). The statement on the two K3 models is Section~\ref{subsec_symmetry_review}, together with Construction~\ref{const_Gepner16}~(2) and Example~\ref{ex_Gepner2}.

We emphasize that Theorem~B~(2) singles out the stabilizer of $\cN=(4,1)$ supersymmetry, not that of $\cN=(4,4)$ supersymmetry, on which the literature on K3 sigma models mostly focuses: the symmetries preserving $\cN=(4,4)$ supersymmetry are classified in \cite{gaberdiel2011symmetries}, and form subgroups of the Conway group $Co_0$. The stabilizer of $\cN=(4,1)$ supersymmetry is in general strictly larger; for $(1)^6\sslash C_3$ it is $C_3^{\,5}\rtimes A_6$, containing $\Stab^{\cN=(4,4)} \cong C_3^{\,4}\rtimes A_6$ with index $3$ (Section~\ref{subsec_symmetry_review}). The criterion of Theorem~B, the vanishing of the mixed anomaly with $U(1)$, is formulated within equivariant $\TMF$ and produces exactly $\Stab^{\Nfourone}$. This is as expected, since a theory enters $\TMF$ through an $\cN=1$ supersymmetry on the right-moving side only, and we regard it as evidence that equivariant $\TMF$ correctly detects $\cN=(4,1)$ supersymmetry.

\paragraph{Organization.}
Section~\ref{sec_dual} explains the dual symmetry, first in two-dimensional field theory and then in equivariant $\TMF$. Section~\ref{sec_Aut} reviews Gepner models and their symmetry groups. Section~\ref{sec_main} constructs the classes, carrying out the construction for $(1)^6\sslash C_3$ in full and then for general Gepner models. The constructions are proved assuming three inputs from ongoing work: twisted equivariant $\TMF$ for twists in $P^4BO$ (Fact~\ref{fact_res_transfer}), genuinely equivariant power operations \cite{gepner-gregoric-strict}, and the duality \eqref{eq_intro_duality} \cite{gepner-yamashita-dual}.

\section{Dual symmetry: physics and equivariant TMF}\label{sec_dual}

This section presents the first message of this article: the dual symmetry produced by gauging a finite abelian symmetry, first in two-dimensional field theory and then in twisted equivariant $\TMF$ (Fact~\ref{fact_gauging_duality}), ending with the example used for the Gepner models.

\subsection{Gauging and the dual symmetry}\label{subsec_dual_physics}\label{subsubsec_gauging_review}

An \emph{internal symmetry} is a unitary automorphism of the full local conformal field theory that preserves fermion parity and fixes the vacuum and both stress tensors. It may act nontrivially on the other chiral fields (Section~\ref{subsec_SCFT_review}). We specify separately which superconformal generators it must fix pointwise. For a finite group $G$ of internal symmetries, the \emph{'t Hooft anomaly} is the obstruction to coupling the theory consistently to $G$-bundles on the worldsheet. For bosonic theories it is a class in $H^3(BG; U(1))$; for fermionic theories, such as the superconformal theories considered here, it is a class in the Pontryagin dual of the corresponding spin-bordism group \cite{tachikawa2020gauging, kapustin2015fermionic}.

Let $\cT$ be a two-dimensional theory with a finite symmetry group $\Gamma$ whose 't Hooft anomaly is $\alpha$, and let $H \subset \Gamma$ be a normal abelian subgroup on which $\alpha$ is trivial. Gauging $H$ means coupling $\cT$ to flat $H$-bundles and summing over them; the choice of a trivialization of $\alpha|_H$ --- a discrete torsion, including for fermionic theories the stacking with an invertible spin theory --- is part of the data. In the Hamiltonian picture, the Hilbert space is projected onto the $H$-invariant states, and for each $h \in H$ the \emph{$h$-twisted sector}, the states living at the end of the $h$-defect, is adjoined and projected likewise \cite{tachikawa2020gauging}; triviality of the anomaly on $H$ makes the twisted sectors mutually local. On a torus, the partition function of the gauged theory is
\ie \label{eq_orbifold_sum}
Z_{\cT\sslash H}(\tau) = \frac{1}{|H|} \sum_{h_1 h_2 = h_2 h_1} Z_{\cT}(\tau; h_1, h_2),
\fe
where $Z_{\cT}(\tau; h_1, h_2)$ is the partition function twisted by $h_1$ along one cycle and $h_2$ along the other. The gauged theory carries a canonical \emph{dual} (or \emph{quantum}) symmetry $\widehat H = \Hom(H, U(1))$ \cite{vafa1989quantum}: a character $\chi$ acts on the $h$-twisted sector by $\chi(h)$, and inserting $\chi$ along a cycle weights the sum \eqref{eq_orbifold_sum} by $\chi$ of the holonomy along the other cycle. Gauging $\widehat H$ recovers $\cT$ \cite{bhardwaj2018finite}.

When $H$ sits inside a larger symmetry group $\Gamma$ of $\cT$, the quotient $G = \Gamma/H$ survives the gauging alongside $\widehat H$, and the symmetry group and the anomaly of $\cT\sslash H$ are determined by those of $\cT$ \cite{tachikawa2020gauging}. We describe the case used in this paper: $H$ is central, $\kappa \in H^2(BG;H)$ is the class of the extension, and $\alpha = p^*\xi$ is pulled back from $G$. Then the symmetry group of $\cT\sslash H$ is the product $\widehat H \times G$, and its anomaly is
\ie \label{eq_dual_anomaly_physics}
\xi + \langle \hat a \cup \kappa \rangle \in H^3(B(\widehat H\times G); U(1)).
\fe
Here $\hat a \in H^1(B\widehat H;\widehat H)$ is the tautological class and $\langle-,-\rangle$ the evaluation pairing. The second term is a mixed anomaly between $\widehat H$ and $G$. Choosing lifts $\tilde g\in\Gamma$ of elements $g\in G$, we have $\tilde g\tilde h=\kappa(g,h)\,\widetilde{gh}$. After gauging $H$, a dual symmetry line labelled by $\chi\in\widehat H$ crossing the junction of the $g$- and $h$-defects picks up the phase $\chi(\kappa(g,h))$, giving the mixed anomaly $\langle\widehat a\cup\kappa\rangle$. Conversely, gauging $\widehat H$ in the theory with anomaly \eqref{eq_dual_anomaly_physics} recovers the original extension $\Gamma$ of $G$ by $H$, with anomaly $p^*\xi$. Gauging thus exchanges an extension class with a mixed anomaly \cite{tachikawa2020gauging, gaiotto2015generalized}.

The dual symmetry and this exchange are instances of a general formalism, which we recall for bosonic theories. The finite symmetries of a two-dimensional theory, with their anomaly, form a fusion category $\mathcal C$; for a group $\Gamma$ with anomaly $\alpha$ it is the category $\mathrm{Vec}_\Gamma^\alpha$ of $\Gamma$-graded vector spaces with associator $\alpha$. A gauging is specified by a symmetric special Frobenius algebra object $A$ in $\mathcal C$ \cite{fuchs2002tft, frohlich2010defect, bhardwaj2018finite}, which for the gauging of $H$ above is the group algebra $\bigoplus_{h \in H} h$ twisted by the discrete torsion. The symmetries of the gauged theory form the category ${}_A\mathcal C_A$ of $A$-$A$-bimodules, which is Morita equivalent to $\mathcal C$, and every fusion category Morita equivalent to $\mathcal C$ arises in this way \cite{muger2003subfactors, ostrik2003module}. In the case above, ${}_A\mathcal C_A$ is the pointed fusion category of $\widehat H \times G$ with the anomaly \eqref{eq_dual_anomaly_physics}.

A basic example, used throughout Section~\ref{sec_main}, is the $K$-fold cover $\Gamma=U(1)\to U(1)_R$, $v\mapsto v^K$, with kernel $H=C_K$. In the Gepner construction a Neveu--Schwarz (NS) state of $R$-charge $q$ has integral weight $Kq$ under the covering circle. After gauging $C_K$, the NS charges are integral. A positive winding of the spatial $U(1)_R$ holonomy lifts to a path from $1$ to $\zeta_K=e^{2\pi i/K}$. Thus positive unit spectral flow $\mathsf F_1$ (Section~\ref{subsec_SCFT_review}) takes the $a$-th twisted sector to the $(a+1)$-st. Since the generator $Q$ of $\widehat{C_K}$ acts in sector $a$ by $\zeta_K^a$, we have $Q\mathsf F_1Q^{-1}=\zeta_K\mathsf F_1$.
This is the phase predicted by \eqref{eq_dual_anomaly_physics}, since the extension class $\kappa=c_1\bmod K$ evaluates to $1\in\Z/K$ on one unit of $R$-flux.

More generally, let $\cG$ be a finite group of symmetries fixing the left-moving $\mathcal N=2$ generators. For $g\in\cG$, unit spectral flow multiplies the $g$-eigenvalue of a state by a phase $\lambda(g)$. The character $\lambda$ measures the mixed anomaly between $U(1)_R$ and $\cG$. In the Gepner models, flowing the $\cG$-invariant vacuum gives the state created by the unit spectral-flow operator $X$. Thus $gXg^{-1}=\lambda(g)X$, with $\lambda(Q)=\zeta_K$ in the example above. We compute this character independently in equivariant $\TMF$ in Constructions~\ref{const_Gepner16} and~\ref{const_Gepner_general}.

\subsection{Twists}\label{subsec_dual_twists}

To state the counterpart of this duality, we set up twisted equivariant $\TMF$. We follow the conventions of \cite{lin2024topological}, and collect here the twist calculus used throughout the paper.

\begin{notation}[{Conventions on twists}]\label{notation_twist_general}\label{notation_Tw}\label{notation_twist_U(1)}\label{notation_twist_SU(2)}\label{notation_rescaling}\label{lem_rescaling_twist}
    \begin{enumerate}
        \item $P^4 BO$ is the fourth Postnikov truncation of $BO$; it classifies anomalies of $2$-dimensional spin QFTs, because $P^4 BO \times \Z \sim \Sigma^4 I_\Z\MSpin$ connectively \cite{freed2021reflection, tachikawa2023topological}. A twist on a compact Lie group $G$ is a class $\alpha \in [BG, P^4BO]$. A real representation $V$ of $G$ determines a twist via $BG \to BO \to P^4BO$, depending only on the underlying virtual real representation.
        \item Let $P^4BSO := \tau_{\ge 2}P^4BO$, with $\pi_2 = \Z/2$, $\pi_4 = \Z$ and $k$-invariant $\beta Sq^2 \iota_2$, and for a space $X$ set $\Tw(X) := [X, P^4BSO]$. The fiber sequence $K(\Z,4) \to P^4BSO \xrightarrow{w_2} K(\Z/2,2)$ gives an exact sequence
        \ie \label{eq_Tw_exact}
        0 \to H^4(X;\Z) \xrightarrow{\ \iota\ } \Tw(X) \xrightarrow{\ w_2\ } H^2(X;\Z/2) \xrightarrow{\ \beta Sq^2\ } H^5(X;\Z),
        \fe
        in which $\iota$ is injective. For connected $X$ the forgetful map $\Tw(X) \to [X, P^4BO]$ is injective, with image the twists with vanishing $w_1$-layer. Elements of $\iota(H^4(X;\Z))$ are called \emph{bosonic}; for a compact Lie group $G$ we identify the torsion of $H^4(BG;\Z)$ with $H^3(BG;\bT)$. The twist of a complex virtual representation $V$ lies in $\Tw$, with $w_2([V]) = c_1(V) \bmod 2$. Throughout this paper, a \emph{torus} means a compact connected abelian Lie group. For a torus $T$, $\Tw(BT)$ is the group of integral symmetric bilinear forms on the cocharacter lattice (Lemma~\ref{lem_torus_twist_descent}).
        \item For $U(1)$, let $x \in H^2(BU(1); \Z)$ denote the first Chern class of the fundamental representation $L := V_{U(1)}$, and $y \in H^2(BC_n; \Z)$ its restriction along $C_n \hookrightarrow U(1)$, so that $H^*(BU(1); \Z) = \Z[x]$ and $H^*(BC_n; \Z) = \Z[y]/(ny)$. We have $[BU(1), P^4 BO] = \Z\cdot[\overline L]$ with $\overline L := L - \underline\C$, and the natural map $K(\Z,4) \to P^4BO$ sends $x^2 \mapsto 2[\overline L]$; because of this, we also denote the generator by $\frac{x^2}{2} := [\overline L] = \Utw$. For an integer $t$, ``$U(1)$ with twist $= t$'' means the twist $t \cdot \Utw$, and in this convention $\TMF^{U(1)_{\tw = t}} \simeq \Sigma^{-2t} \TJF_t$. Here $\TJF_t := \Gamma(\cE; \cO_{\cE}(te))$ is the spectrum of \emph{topological Jacobi forms} \cite{bauer2025topological} (see also \cite[Example 2.25]{lin2024topological}), the global sections of the spectral refinement of the line bundle $\cO_{\cE}(te)$ on the universal elliptic curve $\cE$ with zero section $e$. Its homotopy groups map to integral weakly holomorphic Jacobi forms, $\pi_m\TJF_t$ to those of weight $\frac m2 - t$ and index $\frac t2$; so an element of $\pi_0\TMF^{U(1)_{\tw = t}} = \pi_{2t}\TJF_t$ has a character of weight $0$ and index $\frac t2$.
        \item For $SU(2)$, we have $[BSU(2), P^4 BO] = \Z \cdot [\overline{V}_{SU(2)}]$ with $\overline V_{SU(2)} := V_{SU(2)} - \underline \C^2$, and ``$SU(2)$ with twist $= t$'' means the twist $t \cdot [\overline V_{SU(2)}]$. Since $\res_{SU(2)}^{U(1)} V_{SU(2)} = L \oplus L^{-1}$, whose twist class is $2 \cdot \Utw$, ``$SU(2)$ with twist $= t$'' restricts to ``$U(1)$ with twist $= 2t$''.
        \item For a positive integer $n$, we denote by $\varphi_n \colon U(1) \to U(1)$, $u \mapsto u^n$, the $n$-th power homomorphism, so that $\res_{\varphi_n} L = L^n$ and $\varphi_n^* x = nx$. Since $\varphi_n^*(t\cdot\Utw) = n^2 t\cdot\Utw$, restriction along $\varphi_n$ gives a morphism of $\TMF$-module spectra $\res_{\varphi_n} \colon \TMF^{U(1)_{\tw = t}} \to \TMF^{U(1)_{\tw = n^2 t}}$.
    \end{enumerate}
\end{notation}

The general theory of twisted equivariant $\TMF$ is still under development. In this paper we only use twists coming from $BO$, i.e.\ classes in $[BG, P^4BO]$, and we admit the following input.

\begin{fact}[{\cite{gepner-yamashita-dual}}]\label{fact_res_transfer}\label{fact_twisted_TMF}
	For each compact Lie group $G$ and each twist $\alpha \in [BG, P^4BO]$, there is a $\TMF$-module spectrum $\TMF^{G_{\tw = \alpha}}$, called \emph{$G$-equivariant $\alpha$-twisted $\TMF$}, depending up to equivalence only on the class $\alpha$, such that $\TMF^{G_{\tw = V - \dim V}} \simeq \Sigma^{-\dim V}(\TMF \otimes S^V)^G$ for a real representation $V$ of $G$, whose twist is that of Notation~\ref{notation_twist_general}~(1). Let $f \colon G' \to G$ be a homomorphism of compact Lie groups and $\tau \in [BG, P^4BO]$ a twist.
	\begin{enumerate}
		\item Restriction along $f$ is a morphism $\res_f \colon \TMF^{G_{\tw = \tau}} \to \TMF^{G'_{\tw = f^*\tau}}$ of $\TMF$-module spectra, contravariantly functorial in $f$.
		\item If $f$ has finite kernel and finite cokernel, there is a transfer morphism of $\TMF$-module spectra, $\tr_f \colon \TMF^{G'_{\tw = f^*\tau}} \to \TMF^{G_{\tw = \tau}}$.
        \item Let $f \colon G' \to G$ be surjective with finite kernel, let $\iota_0 \colon K_0 \to G$ be a homomorphism of compact Lie groups, and let $f_0 \colon K_0' := G' \times_G K_0 \to K_0$ and $\iota_0' \colon K_0' \to G'$ be the induced maps. Then $\res_{\iota_0} \circ \tr_f = \tr_{f_0} \circ \res_{\iota_0'}$.
	\end{enumerate}
    We use transfers only along homomorphisms with finite kernel, so that no adjoint shift on the twist appears.
\end{fact}

The twists of tori are completely described by bilinear forms. This controls the descent of twists along quotients of tori, which we use repeatedly.

\begin{lem}\label{lem_torus_twist_descent}
    Let $T$ be a torus with cocharacter lattice $N$ and character lattice $N^\vee = H^2(BT; \Z)$.
    \begin{enumerate}
        \item Assigning to an integral symmetric bilinear form $B$ on $N$ the class $q_B := \frac{B(x,x)}{2}$ defines an isomorphism from the group of integral symmetric bilinear forms on $N$ onto $\Tw(BT)$, under which $w_2(q_B)$ is the mod-$2$ reduction of the diagonal of $B$. A character $\chi \in N^\vee$ contributes the form $\chi \otimes \chi$; for $T = U(1)$ this recovers the convention $t \cdot \Utw$, with $B = (t)$.
        \item Every integral symmetric bilinear form arises from a virtual complex representation of virtual dimension $0$: in terms of a basis $(f_i)$ of $N^\vee$, the forms $f_i \otimes f_i$ and $f_i \otimes f_j + f_j \otimes f_i = (f_i + f_j)^{\otimes 2} - f_i^{\otimes 2} - f_j^{\otimes 2}$ span the group of integral symmetric forms, and each is a $\Z$-combination of classes of characters.
        \item Let $C \subset T$ be a finite subgroup and $T' := T/C$, with cocharacter lattice $N' \supset N$. Under the isomorphism of (1), the pullback $\Tw(BT') \to \Tw(BT)$ is the restriction of forms along $N \subset N'$; it is injective, and its image consists of the forms which are integral on $N'$. The descended twist is again realized by a virtual representation of $T'$, by (2).
    \end{enumerate}
\end{lem}
\begin{proof}
    This follows from \eqref{eq_Tw_exact}, since $\beta Sq^2$ vanishes on $BT$, by computing with first Chern classes and, for (3), with the inclusion $(N')^\vee \subset N^\vee$ of character lattices.
\end{proof}

When a torus twist is restricted along the product of a circle and a finite subgroup, its mixed part is computed by the bilinear form.

\begin{lem}\label{lem_torus_mixed}
    Let $\overline T = (N' \otimes \R)/N'$ be a torus with cocharacter lattice $N'$, let $B$ be an integral symmetric bilinear form on $N'$, and let $q_B \in \Tw(B\overline T)$ be the corresponding twist (Lemma~\ref{lem_torus_twist_descent}). Let $u \in N'$, regarded as a homomorphism $U(1) \to \overline T$, and let $A \subset \overline T$ be a finite subgroup. Then the mixed part of the restriction of $q_B$ along $U(1) \times A \to \overline T$, $(z, a) \mapsto u(z)\,a$, is $x \cdot \lambda$, where
    \ie \label{eq_torus_mixed}
    \lambda\left( [\tilde a] \right) = \exp\left( 2\pi i\, B(u, \tilde a) \right) \qquad \left( \tilde a \in N' \otimes \Q,\ [\tilde a] \in A \right).
    \fe
\end{lem}
\begin{proof}
    Writing $q_B$ in terms of characters of $\overline T$, the cross term of its restriction is $x$ times the restriction to $A$ of the character $B(u, -) \in (N')^\vee$.
\end{proof}

Finally, the mixed part of a twist between $U(1)$ and a finite group is always of the form $x \cdot (\mbox{character})$, and is therefore computable on generators; the anomaly analysis in Sections~\ref{subsec_Gepner16} and \ref{subsec_general} rests on this fact.

\begin{lem}\label{lem_mixed_character}
    Let $G$ be a finite group. For every twist $\tau \in [B(U(1)\times G), P^4BO]$ there is a unique character $\lambda_\tau \in \Hom(G, U(1)) \simeq H^2(BG; \Z)$ such that
    \ie \label{eq_mixed_character_decomposition}
    \tau = \left( \tau|_{U(1)} \boxplus \tau|_{G} \right) + x \cdot \lambda_\tau,
    \fe
    where $x \cdot \lambda_\tau$ denotes the image of the K\"unneth class $x \otimes \lambda_\tau \in H^4(B(U(1)\times G); \Z)$ under $K(\Z,4) \to P^4BO$. The formation of $\lambda_\tau$ is compatible with restrictions: for a subgroup $H \subset G$ one has $\lambda_{\tau|_{U(1)\times H}} = \lambda_\tau|_H$. Consequently, $\lambda_\tau$ is determined by the restrictions of $\tau$ to the subgroups $U(1) \times \langle g \rangle$, for elements $g$ generating the abelianization $G^{\mathrm{ab}}$.
\end{lem}
\begin{proof}
    Since $H^1(BU(1);\Z/2) = 0$, the K\"unneth formula and \eqref{eq_Tw_exact} show that $\tau - (\tau|_{U(1)} \boxplus \tau|_G)$ is the image of a class in $H^4(B(U(1)\times G);\Z)$ vanishing on $U(1)$ and on $G$; such a class is $x\cdot\lambda$ for a unique character $\lambda$.
\end{proof}

\subsection{The dual symmetry in equivariant $\TMF$}\label{subsec_dual_TMF}

The counterpart in equivariant $\TMF$ of the gauging of Section~\ref{subsec_dual_physics} is a duality between the twisted equivariant $\TMF$ of a central extension and that of its dual, which refines the transfer. We state it in the generality used in this paper.

Let $H$ be a finite abelian group and let $\widehat H := \Hom(H, U(1))$ be its Pontryagin dual. Let $G$ be a compact Lie group, and let $1 \to H \to \Gamma \xrightarrow{\,p\,} G \to 1$ be a central extension of compact Lie groups, with extension class $\kappa \in H^2(BG; H)$. The \emph{dual group} is the product $\Gamma^\vee := \widehat H \times G$, with projection $p^\vee \colon \Gamma^\vee \to G$ and splitting $s \colon G \to \Gamma^\vee$, $g \mapsto (1, g)$. Let $\hat a \in H^1(B\Gamma^\vee; \widehat H)$ be the class of the projection $\Gamma^\vee \to \widehat H$. The cup product of $\hat a$ with $(p^\vee)^*\kappa$, followed by the evaluation pairing $\widehat H \otimes H \to \bT$, is a class in $H^3(B\Gamma^\vee; \bT)$; we denote by $\beta_\kappa \in H^4(B\Gamma^\vee; \Z)$ its image under the Bockstein isomorphism $H^3(B\Gamma^\vee;\bT) \cong H^4(B\Gamma^\vee;\Z)_{\mathrm{tors}}$. For $H = C_K$, identifying $H$ and $\widehat H$ with $\Z/K$, we have $\beta_\kappa = \mathrm{Bock}(\hat a \cup \kappa)$ for the integral Bockstein $\mathrm{Bock} \colon H^3(-;\Z/K) \to H^4(-;\Z)$.

\begin{fact}[Gepner--Yamashita \cite{gepner-yamashita-dual}]\label{fact_gauging_duality}
    Let $H$, $G$, $\Gamma$, $\kappa$ and $\beta_\kappa$ be as above, and let $\xi \in \Tw(BG)$. Then there is an equivalence of $\TMF$-module spectra
    \ie \label{eq_duality_equivalence}
    D_{\kappa,\xi} \colon \TMF^{\Gamma_{\tw = p^*\xi}} \xrightarrow{\ \simeq\ } \TMF^{\Gamma^\vee_{\tw = \iota\beta_\kappa + (p^\vee)^*\xi}}
    \fe
    with the following properties.
    \begin{enumerate}
        \item The equivalence $D_{\kappa,\xi}$ is linear over $\TMF^{G}$, which acts on its source through $p^*$ and on its target through $(p^\vee)^*$.
        \item Let $f \colon G_1 \to G$ be a homomorphism of compact Lie groups and let $\Gamma_1 := \Gamma \times_G G_1$ be the pulled-back extension, with class $f^*\kappa$. Then $D_{f^*\kappa, f^*\xi}$ and $D_{\kappa,\xi}$ are intertwined by the restrictions along $\Gamma_1 \to \Gamma$ and $\widehat H \times G_1 \to \widehat H \times G$.
        \item The composite of $D_{\kappa,\xi}$ with the restriction along the splitting $s$ is the transfer along $p$:
        \ie \label{eq_transfer_duality}
        \res_s \circ D_{\kappa,\xi} = \tr_p \colon \TMF^{\Gamma_{\tw = p^*\xi}} \to \TMF^{G_{\tw = \xi}}.
        \fe
    \end{enumerate}
\end{fact}

\begin{rem}\label{rem_status_assumptions}\label{lem_no_GW_obstruction}

    Fact~\ref{fact_gauging_duality} is the case needed here of the more general duality proved in \cite{gepner-yamashita-dual}, whose natural formulation is in terms of \emph{$H$-$\widehat H$ dual pairs} over $G$. Such a pair consists of extensions $1 \to H \to \Gamma \to G \to 1$ and $1 \to \widehat H \to \Gamma' \to G \to 1$, with classes $\kappa$ and $\kappa'$, together with compatible bosonic twists $\alpha$ on $\Gamma$ and $\alpha'$ on $\Gamma'$, trivialized on $H$ and on $\widehat H$. Dual pairs are classified by maps from the orbispace $\bfB G$ to the higher orbispace
    \ie \label{eq_def_XH}
    X_{\bfB H} := \fib\left( \bfB^2 H \times \bfB^2 \widehat H \xrightarrow{\ \cup\ } \bfB^4 \bT \right),
    \fe
    and the duality is an equivalence $\TMF^{\Gamma_{\tw = \iota\alpha + p^*\xi}} \simeq \TMF^{\Gamma'_{\tw = \iota\alpha' + p'^*\xi}}$. In the split case $\kappa' = 0$, the twists $\alpha$ and $\alpha'$ are $0$ and $\beta_\kappa$, up to classes inflated from $G$, which are absorbed into $\xi$; this is Fact~\ref{fact_gauging_duality}, and only this case is used in the present paper. The passage from $\xi = 0$ to arbitrary $\xi \in \Tw(BG)$ is formal: the duality is an equivalence of quasi-coherent sheaves over the moduli stack on which $G$-equivariant $\TMF$ is defined, and one tensors it with the line bundle corresponding to $\xi$.
\end{rem}

Two remarks put the duality in context. Over $\C$, it becomes the finite Fourier transform with respect to the Weil pairing on the elliptic curve \cite{gepner-yamashita-dual}. It is also formally analogous to topological T-duality \cite{bouwknegt2004tduality, bunke2005topology}, in which the Chern class of a circle bundle and the $H$-flux are exchanged and the pairs are classified by maps to a universal space; here $X_{\bfB H}$ of \eqref{eq_def_XH} plays the role of that space, and $\kappa$ is exchanged with $\beta_\kappa$. This is an analogy of structure, not a theorem relating the two dualities.

\subsection{Example: gauging $C_K \subset U(1)$}\label{subsec_dual_example}

The following special case of Fact~\ref{fact_gauging_duality} is the topological counterpart of the example at the end of Section~\ref{subsec_dual_physics}. It is the $U(1)_R$-part of the Gepner construction.

\begin{ex}\label{ex_dual_CK}
    Let $K \ge 1$ and $n \in \Z$. Let $\Gamma = U(1)$, let $H = C_K \subset U(1)$, and identify $G = U(1)/C_K$ with $U(1)$ via $\varphi_K \colon z \mapsto z^K$. Let $x$ denote the generator of $H^2(BU(1);\Z)$ on either side. Then $\kappa = x \bmod K$, and Fact~\ref{fact_gauging_duality} with $\xi = n\cdot\Utw$ gives an equivalence
    \ie \label{eq_ex_dual_CK}
    D \colon \TMF^{U(1)_{\tw = K^2 n}} \xrightarrow{\ \simeq\ } \TMF^{[\widehat{C_K} \times U(1)]_{\tw = n\cdot\Utw + x\hat y}}, \qquad \res_s \circ D = \tr_{\varphi_K},
    \fe
    where $\hat y = \mathrm{Bock}(\hat a) \in H^2(B\widehat{C_K};\Z)$. By Lemma~\ref{lem_mixed_character}, the mixed part of the twist is the character $Q \mapsto \zeta_K$ of $\widehat{C_K}$, where $Q$ is the generator dual to $\zeta_K \in C_K$. So the dual symmetry has a mixed anomaly with $U(1)$.
\end{ex}
\begin{proof}
    The class of the extension $C_K \to U(1) \xrightarrow{\varphi_K} U(1)$ is the reduction of $x$ modulo $K$, and $\varphi_K^*(n\cdot\Utw) = K^2n\cdot\Utw$. Hence $\beta_\kappa = \mathrm{Bock}(\hat a \cup \bar x) = \hat y\, x$.
\end{proof}

\section{Gepner models and their symmetries}\label{sec_Aut}

This section reviews the Gepner models and the groups of their symmetries preserving supersymmetry, which are the physical inputs of Section~\ref{sec_main}. The material is standard, and we state it at the level of definitions and references, for mathematicians who are not fluent in the language of conformal field theory.

\subsection{Spectral flow, the elliptic genus and stabilizers}\label{subsec_SCFT_review}

Throughout, a \emph{theory} means a two-dimensional unitary superconformal field theory.
\paragraph{Superconformal field theories and spectral flow.}

A two-dimensional $\cN=(p,q)$ superconformal field theory consists of a pair of vertex operator superalgebras --- the left- and the right-moving \emph{chiral algebras}, containing the $\cN=p$ and the $\cN=q$ super-Virasoro algebras --- and a Hilbert space on which both act, decomposing into a pairing of irreducible left and right modules. The $\cN=2$ superconformal algebra is generated by the stress tensor, two supercurrents of $U(1)$-charge $\pm1$, and the \emph{$U(1)_R$ current} $J$, with central charge $c = 3\widehat c$; the zero mode $J_0$ generates the $U(1)_R$ symmetry, under which states and fields carry a charge $q$. The fermionic fields may be antiperiodic or periodic, giving the \emph{Neveu--Schwarz (NS)} and the \emph{Ramond (R)} sectors.

The $\cN=2$ algebra admits a one-parameter family of automorphisms, the \emph{spectral flow}, which shifts weights and charges by
$(h, q) \mapsto \left(h + \eta q + \frac{\eta^2 \widehat c}{2},\ q + \eta\widehat c\right)$ for $\eta \in \R$.
Physically, the sector flowed by $\eta$ is the theory twisted by the $U(1)_R$ symmetry with holonomy $e^{2\pi i\eta}$, so the spectral-flow sectors form the family of twists of the theory by $U(1)_R$. Flow by $\eta = \pm\frac12$ exchanges the NS and the R sectors, and flow by one unit maps each sector to itself. When $\widehat c$ is a positive integer, the image of the vacuum under unit spectral flow is created by a field of weight $\widehat c/2$ and charge $\widehat c$, the \emph{unit spectral-flow operator}; it is the generator of the Odake algebra reviewed in Section~\ref{subsec_enhancement_review}.

\paragraph{The elliptic genus.}\label{subsubsec_EG_review}

The \emph{elliptic genus} of an $\cN=(2,2)$ (or $\cN=(2,1)$) theory $\cT$ is the trace
\begin{equation}\label{eq:EG}
 \operatorname{Ell}_{\mathcal T}(\tau,z)
 =
 \operatorname{Tr}_{\mathcal H_{RR}}
 \left(
 (-1)^F y^{J_0}
 q^{L_0-c/24}\bar q^{\bar L_0-\bar c/24}
 \right),
 \qquad y=e^{2\pi iz},
\end{equation}
where \(J_0\) is the zero mode of the left-moving \(U(1)_R\) current normalized by
\(J(z)J(w)\sim \hat{c}/(z-w)^2\). It is invariant under deformations of the theory, and for a compact theory with integral $\widehat c = n$ it is a weak Jacobi form of weight $0$ and index $n/2$ \cite{kawai1994elliptic, EichlerZagier}. For a gauged theory $\cT \sslash H$ the elliptic genus is computed by the \emph{orbifold sum} over the flat $H$-bundles on the worldsheet torus, that is, over pairs of commuting holonomies in the space and the time directions; the instance used in this paper is the Gepner orbifold sum \eqref{eq:Gepner-orbifold-elliptic-genus}.

\paragraph{Stabilizers of supersymmetry algebras.}

For a theory $\cT$ with a chosen (\emph{marked}) $\cN=(p,q)$ superconformal algebra inside its chiral algebras, we write $\Stab^{\mathcal N=(p,q)}(\cT)$ for the group of internal symmetries which fix the chosen left-moving $\cN=p$ and right-moving $\cN=q$ superconformal generators. In particular, a transformation which rotates the extra $SU(2)_R$ currents of an $\cN=4$ algebra is not counted as preserving the marked $\cN=4$ algebra, even if it preserves an isomorphic copy of that algebra. The stabilizer of the marked algebra is thus in general smaller than the normalizer of its isomorphism class, and it is the former that we compute in Section~\ref{subsec_symmetry_review}.

\subsection{$\cN = 2$ minimal models}\label{subsec_minimal_review}

For each positive integer $k$,
let $(k)$ denote the unitary $\mathcal N=(2,2)$ minimal model at level $k$,
with the $A$-series modular invariant, and set $d := k+2$.  The central charge is $c_k=\frac{3k}{k+2}$.
In the Landau--Ginzburg description, $(k)$ is the infrared fixed point of the
theory of a single chiral superfield $X$ with superpotential
$W = X^{d}$ \cite{vafa1989string, witten1994landau}.

Irreducible representations of the bosonic subalgebra of the $\mathcal N=2$ superconformal algebra are labeled by triples $(\ell,m,s)$  with
$0\leq \ell\leq k$, $m\in \mathbb Z/2(k+2)\mathbb Z$ and $s\in \mathbb Z/4\mathbb Z$,
subject to $\ell+m+s\equiv0\pmod 2$ and the identification $(\ell,m,s)\sim(k-\ell,m+k+2,s+2)$.
Here \(s\bmod 2\) records the NS/R sector (\(s=0,2\) are the two NS characters and \(s=1,3\) the two R characters), while \(s\) itself is defined modulo \(4\), as the label of the \(U(1)_2\) factor in the coset description. The irreducible representations of the full $\mathcal N=2$ superconformal algebra are obtained by combining the sectors labeled by $(\ell,m,s)$ and  $(\ell,m,s+2)$, which are exchanged by the fermionic generators.
The conformal weight and $U(1)$ charge are
\begin{equation}\label{eq:minimal-weight-charge}
 h_{\ell,m,s}
 =\frac{\ell(\ell+2)-m^2}{4(k+2)}+\frac{s^2}{8}
 \pmod{\mathbb Z},
 \qquad
 q_{\ell,m,s}=\frac{m}{k+2}-\frac{s}{2}
 \pmod{2\mathbb Z}.
\end{equation}
The full A-series minimal model is obtained by the
diagonal left-right pairing of these representations.
The charges lie in $\frac{1}{d}\Z$, so the $U(1)_R$ symmetry acts with
integral charges through its $d$-fold cover; this is the normalization in
which Physical interpretation~\ref{physint_minimal} identifies the minimal
model with its class in equivariant $\TMF$.

The model has a phase symmetry $C_{d}$.  In the
Neveu--Schwarz sector its generator acts by
\begin{equation}\label{eq:phase-action}
 g_k:\ \mathcal H_{\ell,m,s}\longrightarrow
 \exp\!\left(\frac{2\pi i m}{k+2}\right)\mathcal H_{\ell,m,s}
 =e^{2\pi i q_{\ell,m,s}}\mathcal H_{\ell,m,s}.
\end{equation}
The corresponding chiral twist field is the simple current
$U_k=(0,-2,2)\sim(k,k,0)$, with $h(U_k)=\frac{k}{2(k+2)}$ and $q(U_k)=\frac{k}{k+2}$;
it implements one unit of spectral flow and is also the maximal chiral
primary of $(k)$.

The elliptic genus \eqref{eq:EG} of the minimal model is \cite{witten1994landau, kawai1994elliptic}
\begin{equation}\label{eq:minimal-elliptic-genus}
 \operatorname{Ell}_{(k)}(\tau,z)
 =
 \frac{\theta_1\!\left(\tau,\frac{k+1}{k+2}z\right)}
      {\theta_1\!\left(\tau,\frac{1}{k+2}z\right)} ,
\end{equation}
where
\(\theta_1(\tau,z)\) is the odd Jacobi theta function.
In the Landau--Ginzburg description, the numerator and the denominator are
the contributions of the fermionic and the bosonic modes of the superfield $X$,
of $U(1)_R$-charges $\frac{k+1}{d}$ and $\frac{1}{d}$.

\subsection{Gepner models}\label{subsec_Gepner_review}

A Gepner model is built from a tensor product of minimal models by gauging a
diagonal phase symmetry \cite{gepner1987exactly, gepner1988spacetime}.
Consider the tensor product $(k_1)\otimes(k_2)\otimes\cdots\otimes(k_M)$,
set $d_i := k_i + 2$, and set
\begin{equation}\label{eq:K-chat}
 K=\operatorname{lcm}(k_1+2,\ldots,k_M+2),
 \qquad
 \widehat c=\frac c3=\sum_{i=1}^{M}\frac{k_i}{k_i+2}.
\end{equation}
The product of the phase symmetries contains a canonical diagonal subgroup
\begin{equation}\label{eq:diagonal-cyclic-group}
 C_K\longrightarrow\prod_{i=1}^{M}C_{k_i+2},
 \qquad
 1\longmapsto(1,\ldots,1),
\end{equation}
whose generator acts on a state of total $U(1)$ charge $q$ by $e^{2\pi iq}$.
The chiral Gepner construction is the gauging of this diagonal $C_K$.  Equivalently,
it is the simple-current extension of the chiral algebra by the diagonal spectral-flow current
\begin{equation}\label{eq:diagonal-spectral-flow}
 U=U_{k_1}\otimes\cdots\otimes U_{k_M}
\end{equation}
and its powers, with extended vacuum sector $\bigoplus_{a=0}^{K-1}U^a$,
where the sum is understood in the vertex-superalgebra sense when the
spectral-flow current is fermionic.
In the two steps of Section~\ref{subsubsec_gauging_review}, the projection
onto $C_K$-invariant states imposes the integrality $q\in\mathbb Z$ of the
total charge, while the $C_K$-twisted sectors add the nontrivial summands
$U^a$ of the extended vacuum sector and complete the surviving
representations into spectral-flow orbits.  Applying this construction to the left
and right chiral halves and pairing the extended representations diagonally gives
the $\mathcal N=(2,2)$ Gepner model, which we denote by $(k_1)(k_2)\cdots(k_M)\sslash C_K$.
The gauged theory has the quantum symmetry $\widehat{C_K}\cong C_K$; the
remaining phase symmetries descend to
$\bigl(\prod_i C_{k_i+2}\bigr)/C_K$.

The canonical chiral Gepner construction exists as a local spin
conformal field theory if and only if
\begin{equation}\label{eq:integrality}
\widehat c=
 \sum_{i=1}^{M}\frac{k_i}{k_i+2}\in\mathbb Z;\
\end{equation}
if $\widehat c$ is even, the extension is bosonic, and if $\widehat c$ is odd, it is a
vertex-superalgebra extension \cite{gepner1988spacetime}.
This is seen from the monodromy of the spectral-flow currents: they obey
\(h(U^a)=\frac{a^2\widehat c}{2} \pmod{\mathbb Z}\) and
\(U^a(z)U^b(w)\sim (z-w)^{ab\widehat c}U^{a+b}(w)+\cdots\),
so the mutual braiding of the $a$- and $b$-twisted sectors is the phase
$\exp(2\pi iab\widehat c)$.  Triviality of the self-monodromy of the unit
current forces $\widehat c\in\Z$; conversely, for $\widehat c=n\in\mathbb Z$ all
mutual monodromies are trivial, and the remaining self-exchange phase
$(-1)^{na}$ is bosonic statistics for even $n$ and the fermionic sign of a
local supercommutative extension for odd $n$.  In categorical language, the
simple currents $U^a$ form a pointed braided subcategory which is local up to
the canonical fermionic sign.

The elliptic genus \eqref{eq:EG} of the ungauged tensor product is the
product of the minimal-model genera \eqref{eq:minimal-elliptic-genus},
\[
 \operatorname{Ell}_{\mathrm{tens}}(\tau,z)
 =
 \prod_{i=1}^{M}
 \frac{\theta_1\!\left(\tau,\frac{k_i+1}{k_i+2}z\right)}
      {\theta_1\!\left(\tau,\frac{1}{k_i+2}z\right)} ,
\]
of modular index $\widehat c/2$.  Before the gauging it is not in general a Jacobi form in \(z\), since the tensor product still has fractional \(U(1)\) charges.  The elliptic genus of the Gepner model
is the corresponding \(C_K\)-orbifold sum over the flat \(C_K\)-bundles on
the worldsheet torus \cite{kawai1994elliptic},
\begin{equation}\label{eq:Gepner-orbifold-elliptic-genus}
 \operatorname{Ell}_{\mathrm{Gep}}(\tau,z)
 =
 \frac1K
 \sum_{a,b=0}^{K-1}
 \epsilon(a,b)\,
 \exp\!\left[
 2\pi i\,\frac{\widehat c}{2}
 \bigl(ab+a^2\tau+2az\bigr)
 \right]\,
 \operatorname{Ell}_{\mathrm{tens}}(\tau,z+a\tau+b),
\end{equation}
where the sign \(\epsilon(a,b)\) is the spin, or discrete-torsion, refinement.
For \(\widehat c\in\mathbb Z\) one may take $\epsilon(a,b)=(-1)^{\widehat c(a+b+ab)}$;
the failure of this expression to be a spin sign for \(\widehat c\notin\mathbb Z\)
is the elliptic-genus manifestation of the chiral \(C_K\)-gauge anomaly.
For \(\widehat c=n\in\mathbb Z\) the result is a weak Jacobi form of weight
$0$ and index $n/2$, with the standard multiplier for half-integral index
\cite{kawai1994elliptic, EichlerZagier}:
\begin{align}
 \operatorname{Ell}_{\mathrm{Gep}}
 \!\left(\tfrac{a\tau+b}{c\tau+d},\tfrac{z}{c\tau+d}\right)
 &=
 \exp\!\left(2\pi i\,\tfrac n2\,\tfrac{cz^2}{c\tau+d}\right)
 \operatorname{Ell}_{\mathrm{Gep}}(\tau,z),
 \label{eq:Gepner-Jacobi-modular}\\
 \operatorname{Ell}_{\mathrm{Gep}}(\tau,z+\lambda\tau+\mu)
 &=
 (-1)^{n(\lambda+\mu)}
 \exp\!\left[-2\pi i\,\tfrac n2\left(\lambda^2\tau+2\lambda z\right)\right]
 \operatorname{Ell}_{\mathrm{Gep}}(\tau,z).
 \label{eq:Gepner-Jacobi-elliptic}
\end{align}

In the Landau--Ginzburg description, the tensor product is the theory of
chiral superfields $X_1,\ldots,X_M$ with the Fermat superpotential
$W=\sum_{i=1}^M X_i^{k_i+2}$, and the Gepner gauging is the orbifold by
$X_i \mapsto e^{2\pi i/d_i}X_i$ \cite{vafa1989string}.  When
$\sum_{i=1}^M\frac{1}{k_i+2}=1$, equivalently $M = \widehat c + 2$, the
polynomial $W$ has degree $K$ in the weighted projective space
$\mathbb P(K/d_1,\ldots,K/d_M)$, and $W=0$ is a Calabi--Yau hypersurface; for
$(2)^4\sslash C_4$ it is the Fermat quartic K3 surface in $\mathbb P^3$.  In
general, the Landau--Ginzburg orbifold $W\sslash C_K$ is the geometric avatar
of the Gepner model.
\subsection{Enhancement of supersymmetry}\label{subsec_enhancement_review}

The Gepner gauging can remove non-invariant currents of the tensor product,
and its twisted sectors can add new ones: weight-one states enlarge the affine
current algebra, weight-\(3/2\) states the supersymmetry algebra, and
higher-weight states generate nonlinear \(W\)-algebras.  The universal
enhancement comes from the spectral-flow currents themselves.  If
\(\widehat c=n\in\mathbb Z\), the currents \(U^{\pm1}\) of
\eqref{eq:diagonal-spectral-flow} have $(h,q)=\left(\frac n2,\pm n\right)$,
and with their \(\mathcal N=2\) superdescendants they generate the
\emph{Odake algebra} \(\mathcal O_n\)
\cite{odake1989extension, eguchi1989superconformal}.  For \(n=2\) these fields
have weight one and charge \(\pm2\): they are the raising and lowering
currents of \(\widehat{\mathfrak{su}}(2)_1\), and \(\mathcal O_2\) is the small
\(\mathcal N=4\) superconformal algebra; for \(n\ge3\) the enhancement is to a
nonlinear \(W\)-algebra.  Thus every canonical \(A\)-series Gepner model with
\(\widehat c = 2\) has a small \(\mathcal N=4\) algebra; in particular
\((1)^6\sslash C_3\) and \((2)^4\sslash C_4\) do.

\subsection{Symmetry groups of Gepner models}\label{subsec_symmetry_review}
We now describe the subgroup of supersymmetry-preserving symmetries
supplied by the Gepner construction of
Section~\ref{subsec_Gepner_review}. It is generated by the residual
phase symmetries, permutations of equal-level factors, and the quantum
symmetry of the gauging. After gauging the diagonal $C_K$, the residual
phase group and the permutation group are
$P_{\vec k} := \left(\prod_{i=1}^{M} C_{d_i}\right)/C_K$ and
$\Pi_{\vec k} := \{\pi\in S_M\mid k_{\pi(i)}=k_i\}$,
and the quantum symmetry is $\widehat{C_K}\cong C_K$.

The phase and quantum symmetries fix the superconformal generators,
while permutations of equal-level factors fix their diagonal sums.
Consequently, in the notation of the marked stabilizers introduced
in Section~\ref{subsec_SCFT_review}, we have
\begin{equation}\label{eq:Stab21-general}
    \StabGep^{\Ntwoone} := \widehat{C_K}\times
        \bigl(P_{\vec k}\rtimes\Pi_{\vec k}\bigr) \subseteq \Stab^{\mathcal N=(2,2)}
     \subseteq \Stab^{\mathcal N=(2,1)}.
\end{equation}
We call $\StabGep^{\Ntwoone}$ the group of symmetries visible from the
Gepner construction.

For our two main examples, $(1)^6\sslash C_3$ and $(2)^4\sslash C_4$,
the inclusions in \eqref{eq:Stab21-general} are equalities for faithful
actions on NS local fields. Indeed, the weight-one and weight-$3/2$
fields imply that a symmetry fixing the right-moving $\mathcal N=1$
supercurrent must preserve or reverse $\bar J$, and reversal is incompatible
with the left--right pairing of spectral-flow orbits when the left-moving
$\mathcal N=2$ generators are fixed; hence the marked $(2,1)$ and $(2,2)$
stabilizers coincide. Counting the compatible chiral-algebra actions and
the invertible Verlinde lines fixing both chiral algebras pointwise,
including short-orbit resolution, gives orders $9\cdot81\cdot6!$ and
$8\cdot32\cdot4!$, which equal the orders of the subgroups
$\StabGep^{\Ntwoone}$, establishing their exhaustiveness \cite{gaberdiel2011symmetries, Angius:2025ium}; the groups are listed in the table below.

\paragraph{Generators and conventions.}

We fix generators and conventions once and for all.  Let \(Q\) denote the
generator of \(\widehat{C_K}\), acting on the \(a\)-th twisted sector by
\(\zeta_K^{\,a}\), where $\zeta_n := e^{2\pi i/n}$.  Let \(e_i\) denote the
image in \(P_{\vec k}\) of the phase symmetry \eqref{eq:phase-action} of the
\(i\)-th factor itself.\footnote{Other lifts differ by dressing with the quantum symmetry:
\cite{gaberdiel2011symmetries} uses \(\widetilde e_j := Qe_j\), so that
\(\widetilde e(n) = Q^{S(n)}e(n)\).  For \((2)^4\sslash C_4\), the standard lift
of the \(\mathcal N=(4,4)\)-preserving phase symmetries also contains the
fermion-parity factor \(\bigl((-1)^{F_s}\bigr)^{S(n)/2}\) on
\(\{S(n)\equiv0 \bmod 2\}\), which acts trivially on the Neveu--Schwarz
current algebra and does not change the groups below.}
A general element of \(P_{\vec k}\) is written
\(e(n)=\prod_{i=1}^M e_i^{n_i}\) with \(n_i\in\mathbb Z/d_i\mathbb Z\), and we set
\(S(n):=\sum_{i=1}^M n_i\); the vector \(n\) is understood modulo the diagonal shift
\(n_i\mapsto n_i+t\), \(t\in\mathbb Z/K\mathbb Z\).  The permutations
preserve the twisted-sector label and act by
\(\pi Q\pi^{-1}=Q\) and \(\pi e(n)\pi^{-1}=e(\pi n)\), where \((\pi n)_i=n_{\pi^{-1}(i)}\).

\paragraph{The action on the Odake generator.}

Assume \(\widehat c\in\mathbb Z\), so that the left-moving \(\mathcal N=2\)
algebra is extended by the Odake generator \(X = U\) of
\eqref{eq:diagonal-spectral-flow}.  It spans a one-dimensional space of
fields, so every element of \(\Stab^{\Ntwoone}\) acts on it by a scalar.
The generator \(X\) lies in the unit diagonal Gepner sector, so
\(QXQ^{-1}=\zeta_K X\), while each factor \(U_{k_i}\) of \(X\) has
\(m\)-label \(-2\), so by \eqref{eq:phase-action} we have
\(e(n)Xe(n)^{-1} = \exp\!\left(-4\pi i\sum_{i}\frac{n_i}{d_i}\right)X\).
For \(\pi\in\Pi_{\vec k}\), define \(\varepsilon(\pi)\in U(1)\) by \(\pi X\pi^{-1} = \varepsilon(\pi)X\).
Let $t$ be a transposition of two factors of level $k$, and put $m=K/(k+2)$. The field implementing $K$ units of spectral flow, obtained from the iterated operator product of $K$ copies of $X$, lies in the untwisted sector. In each of the two exchanged factors it belongs to the NS vacuum supermodule and has charge $mk=K-2m$, hence fermion parity $(-1)^K$. The graded exchange of the two factors therefore gives $\varepsilon(t)^K=(-1)^K$. Since $t^2=1$, this forces $\varepsilon(t)=-1$ for odd $K$. For even $K$, we choose the lift of the permutation group fixing $X$. This is always possible since multiplying the lifts of odd permutations in any given block of equal-level factors by $Q^{K/2}$  reverses their action on $X$. With this convention, $\varepsilon(\pi)=\sgn(\pi)^K$.
In particular, $\varepsilon=\sgn$ for $(1)^6\sslash C_3$ and $\varepsilon\equiv1$ for $(2)^4\sslash C_4$.
The stabilizer of the marked left-moving Odake algebra is therefore
\begin{equation}\label{eq:Stab-Odake-explicit}
  \StabGep^{\mathcal N=({\rm Odake},1)}
  =
  \left\{
    Q^a e(n)\pi\in
    \widehat{C_K}\times\bigl(P_{\vec k}\rtimes\Pi_{\vec k}\bigr)
    \ \middle|\
    \varepsilon(\pi)
    \exp\!\left[
      2\pi i\left(
        \frac{a}{K}
        -
        2\sum_{i=1}^M\frac{n_i}{d_i}
      \right)
    \right]
    =1
  \right\}.
\end{equation}

\paragraph{The stabilizers of the $\cN=4$ algebras.}

When \(\widehat c=2\), the Odake algebra is the small \(\mathcal N=4\)
superconformal algebra and the Odake generator is the raising current
\(J^+\) of the left-moving \(SU(2)_R\) current algebra, so
\begin{equation}\label{eq:Stab41-equals-Odake-K3}
  \Stab^{\mathcal N=(4,1)}
  =
  \Stab^{\mathcal N=({\rm Odake},1)}
  \qquad(\widehat c=2).
\end{equation}

\paragraph{The right-moving condition and the two examples.}

The \(\mathcal N=(4,4)\) stabilizer is obtained by imposing, in addition,
the analogous condition on the right-moving \(SU(2)_R\) raising current.
For \(\widehat c=2\), the resulting group embeds into the Conway group
\(Co_0\), by the classification of the supersymmetry-preserving symmetry
groups of K3 sigma models \cite{gaberdiel2011symmetries}.  For the two
Gepner models used in this paper, the stabilizers are the following; the
defining formulas, referred to in Section~\ref{sec_main}, are collected
after the table.

\begin{center}
\begin{tabular}{l|ccc}
 & $\Stab^{\cN=(2,1)} = \Stab^{\cN=(2,2)}$ & $\Stab^{\cN=(4,1)} = \Stab^{\cN=(4,2)}$ & $\Stab^{\cN=(4,4)}$ \\
\hline
$(1)^6\sslash C_3$ & $\widehat{C_3}\times(C_3^{\,5}\rtimes S_6)$ & $C_3^{\,5}\rtimes A_6$ & $C_3^{\,4}\rtimes A_6$ \\
$(2)^4\sslash C_4$ & $\widehat{C_4}\times(C_4^{\,3}\rtimes S_4)$ & $C_4^{\,3}\rtimes S_4$ & $(C_2\times C_4^{\,2})\rtimes S_4$
\end{tabular}
\end{center}

In both examples the \((4,1)\) and \((4,2)\) stabilizers agree because every
element of \eqref{eq:Stab21-general} already fixes the right-moving
\(\mathcal N=2\) algebra.

\emph{The model \((1)^6\sslash C_3\).}  Here \(d_i=3\), \(K=3\),
\(P_{\vec k}=(C_3)^6/C_3\cong C_3^{\,5}\), \(\Pi_{\vec k}=S_6\) and
\(\varepsilon(\pi)=\sgn(\pi)\), so \(\Stab^{\mathcal N=(2,1)} = \Stab^{\mathcal N=(2,2)} = \widehat{C_3}\times(C_3^{\,5}\rtimes S_6)\).  The left-moving \(SU(2)_R\) currents
transform as
\begin{equation}\label{eq:16-left-J-action-corrected}
  Q^a e(n)\pi:
  \quad
  J^\pm
  \longmapsto
  \sgn(\pi)\,
  \zeta_3^{\,\pm(a+S(n))}J^\pm.
\end{equation}
Since \(-1\) is not a third root of unity, an odd permutation cannot be
compensated by phase or quantum symmetries, and preservation of the marked
left-moving \(\mathcal N=4\) algebra is equivalent to \(\pi\in A_6\) and
\(a+S(n)\equiv0\pmod3\).  Define
\begin{equation}\label{eq:A3-definition-corrected}
  \mathcal A_3
  :=
  \left\{
    Q^a\prod_{i=1}^6 e_i^{n_i}
    \ \middle|\
    a+\sum_{i=1}^6 n_i\equiv0\pmod3
  \right\}/C_3,
\end{equation}
the graph of the homomorphism \(e(n)\mapsto Q^{2S(n)}\), so that
\(\mathcal A_3\cong C_3^{\,5}\) and
\(\Stab^{\mathcal N=(4,1)}=\mathcal A_3\rtimes A_6\).  Its intersection with
the ordinary phase symmetry is
\(\mathcal A_3\cap C_3^{\,5} = \ker\!\left(S:C_3^{\,5}\to C_3\right) \cong C_3^{\,4}\).
The right-moving currents obey
\(Q^a\colon\bar J^\pm\mapsto\zeta_3^{\,\mp a}\bar J^\pm\), with \(e(n)\)
acting trivially, so the right-moving condition is \(a\equiv0\pmod3\), and
together with the left-moving one it gives \(S(n)\equiv0\pmod3\):
\begin{equation}\label{eq:Stab44-16}
  \Stab^{\mathcal N=(4,4)}\bigl((1)^6\sslash C_3\bigr)
  =
  \left\{
    \prod_{i=1}^6 e_i^{n_i}\pi
    \ \middle|\
    S(n)\equiv0\pmod3,
    \ \pi\in A_6
  \right\}/C_3
  \cong
  C_3^{\,4}\rtimes A_6.
\end{equation}

\emph{The model \((2)^4\sslash C_4\).} We choose the lift of $S_4$ fixing $J^+$. It also fixes $\bar J^+$, since $J^+\bar J^+$ is a permutation-invariant untwisted field. The currents $J^+$ and $\bar J^+$ lie in sectors $1$ and $-1$ with left labels $m_i=-2$ and $0$, respectively. By \eqref{eq:phase-action}, $Q^ae(n)\pi$ therefore acts on $J^\pm$ by $i^{\pm(a-2S(n))}$ and on $\bar J^\pm$ by $i^{\mp a}$. Define
\begin{equation}\label{eq:A4-definition-corrected}
  \mathcal A_4
  :=
  \left\{
    Q^a\prod_{j=1}^4 e_j^{n_j}
    \ \middle|\
    a-2\sum_{j=1}^4 n_j\equiv0\pmod4
  \right\}/C_4.
\end{equation}
This is the graph of $e(n)\mapsto Q^{2S(n)}$, so $\mathcal A_4\cong C_4^{\,3}$ and $\Stab^{\mathcal N=(4,1)}=\mathcal A_4\rtimes S_4$. Fixing both sets of currents requires $a\equiv0\pmod4$ and $S(n)$ even, giving $\Stab^{\mathcal N=(4,4)}\cong(C_2\times C_4^{\,2})\rtimes S_4$.

\section{Main results and proof}\label{sec_main}

In this section we realize the symmetries of Gepner models in equivariant $\TMF$. All results are proved assuming the setup of Fact~\ref{fact_twisted_TMF} and two further inputs: Fact~A $=$ Fact~\ref{fact_power_operation}, the power operations, and Fact~B $=$ Fact~\ref{fact_gauging_duality}, the duality. The construction is carried out for $(1)^6 \sslash C_3$ with complete proofs in Section~\ref{subsec_Gepner16}, and outlined in general in Section~\ref{subsec_general}. The Physical interpretations make no mathematical assertion. Throughout, $C_n \subset U(1)$ denotes the cyclic group of order $n$ and $\zeta_n := e^{2\pi i/n}$.

\subsection{Power operations and products}\label{subsec_prelim_TMF}

The twist conventions are those of Section~\ref{subsec_dual_twists}. Here we state the remaining input, the genuinely equivariant power operations of $\TMF$ from the work in preparation \cite{gepner-gregoric-strict}, and the external products of equivariant classes.

\begin{fact}[{\cite{gepner-gregoric-strict}}]\label{fact_power_operation}
    For each positive integer $N$, each compact Lie group $G$ and each twist $\alpha \in [BG, P^4BO]$, there is a power operation
    \ie \label{eq_power_operation}
    P_N \colon \TMF^{G_{\tw = \alpha}} \to \TMF^{[G^N \rtimes S_N]_{\tw = \alpha^{\boxplus N}}},
    \fe
    where $\alpha^{\boxplus N}$ denotes the $N$-fold external sum of $\alpha$ on $G^N$, equipped with its natural $S_N$-equivariant structure. The operation $P_N$ refines the $N$-fold external product, is natural with respect to restrictions along homomorphisms $G' \to G$, and is compatible with the multiplicative structure.
\end{fact}

No written account of Fact~\ref{fact_power_operation} is available yet, and its formulation may be adjusted when \cite{gepner-gregoric-strict} appears.

The following fact allows us to take external products of equivariant classes, and to pass between $U(1)$- and $SU(2)$-equivariance at the minimal twist. For compact Lie groups $G$ and $H$, the external sum of twists is the canonical map
\ie \label{eq_boxplus}
[BG, P^4 BO] \times [BH, P^4 BO] \xrightarrow{\ \boxplus\ } [B(G \times H), P^4 BO],
\fe
which is not surjective in general.

\begin{fact}\label{fact_product_TMF}\label{fact_SU2_U1}\label{lem_nonmixed_equiv}
    \begin{enumerate}
        \item \cite{gepner-meier-integral} For compact Lie groups $G$ and $H$ with twists $\alpha_G$ and $\alpha_H$, there is an equivalence of $\TMF$-module spectra
        \ie
        \TMF^{[G\times H]_{\tw = \alpha_G \boxplus \alpha_H}} \simeq \TMF^{G_{\tw=\alpha_G}} \otimes_\TMF \TMF^{H_{\tw=\alpha_H}}.
        \fe
        The equivalence requires the twist on $G \times H$ to be of the product form $\alpha_G \boxplus \alpha_H$ (Definition~\ref{def_nomixedanomaly}).
        \item Restriction from $SU(2)$ to $U(1)$ is an equivalence $\TMF^{SU(2)_{\tw = 1}} \simeq \TMF^{U(1)_{\tw = 2}}$ \cite{bauer2025topological, lin2024topological}.
        \item Consequently, by (1) and (2), for any compact Lie group $G$ with twist $\alpha \in [BG, P^4 BO]$, the restriction along $U(1) \times G \hookrightarrow SU(2) \times G$ is an equivalence
        \ie
        \res_{SU(2) }^{U(1)} \colon \TMF^{[SU(2) \times G]_{\tw = 1 \boxplus \alpha}} \xrightarrow{\ \simeq\ } \TMF^{[U(1) \times G]_{\tw = 2 \boxplus \alpha}}.
        \fe
    \end{enumerate}
\end{fact}

\subsection{From $\cN=(2,1)$ to $\cN=(4,1)$: the lifting criterion}\label{subsec_lifting}

We now decide when a class which is equivariant for $U(1)\times\cG$ lifts along the restriction from $SU(2)\times\cG$ (Proposition~\ref{prop_lifting}); this is the passage from $\cN=(2,1)$ to $\cN=(4,1)$ supersymmetry in equivariant $\TMF$. The obstruction is the following.

\begin{defn}\label{def_nomixedanomaly}
    Let $\cG$ be a compact Lie group and $\tau \in [B(U(1)\times\cG), P^4BO]$ a twist. We say that $\tau$ \emph{has no mixed anomaly} (between $U(1)$ and $\cG$) if it is in the image of the product map \eqref{eq_boxplus} for the groups $U(1)$ and $\cG$.
    For a subgroup $\cG \subset \cG'$ and a twist $\tw$ on $U(1) \times \cG'$, we say that \emph{$\cG$ has no mixed anomaly with $U(1)$} if the restriction of $\tw$ to $U(1)\times\cG$ has no mixed anomaly.
\end{defn}

\begin{prop}\label{prop_lifting}
Let $\cG$ be a compact Lie group, and let $\tau \in [B(U(1)\times\cG), P^4BO]$ be a twist whose restriction to $U(1)$ is $2\cdot\Utw$.
\begin{enumerate}
\item The twist $\tau$ is the restriction of a twist on $SU(2)\times\cG$ if and only if $\tau$ has no mixed anomaly. In this case $\tau = 2\boxplus\alpha$ with $\alpha := \tau|_{\cG}$, and $\tau$ is the restriction of $1\boxplus\alpha$.
\item In this case, the restriction $\TMF^{[SU(2)\times\cG]_{\tw = 1\boxplus\alpha}} \to \TMF^{[U(1)\times\cG]_{\tw = 2\boxplus\alpha}}$ is an equivalence; in particular, every class lifts uniquely.
\item If $\cG$ is finite, the mixed part of $\tau$ is $x\cdot\lambda_\tau$ for a character $\lambda_\tau$ of $\cG$ (Lemma~\ref{lem_mixed_character}). A subgroup of $\cG$ has no mixed anomaly with $U(1)$ if and only if it lies in $\ker\lambda_\tau$, so $\ker\lambda_\tau$ is the unique maximal such subgroup.
\end{enumerate}
\end{prop}
\begin{proof}
For (1), recall that the homotopy groups of $P^4BO$ are $\Z/2$, $\Z/2$ and $\Z$ in degrees $1$, $2$ and $4$, so that a twist has layers in $H^1(-;\Z/2)$, $H^2(-;\Z/2)$ and $H^4(-;\Z)$ (Notation~\ref{notation_twist_general}~(2)). Since $BSU(2)$ is $3$-connected with free integral cohomology, the K\"unneth decompositions of these three groups for $B(SU(2)\times\cG)$ have no mixed components. Let $\sigma$ be a twist on $SU(2)\times\cG$, and let $\delta := \sigma - (\sigma|_{SU(2)}\boxplus\sigma|_{\cG})$, whose restrictions to $BSU(2)$ and to $B\cG$ vanish. The $w_1$-layer of $\delta$ therefore vanishes, so $\delta$ lies in $\Tw$; its $w_2$-layer vanishes, so $\delta = \iota(\gamma)$ by \eqref{eq_Tw_exact}; and $\gamma \in H^4(B(SU(2)\times\cG);\Z)$ vanishes on both factors, by the injectivity of $\iota$ and of $\Tw \to [-, P^4BO]$ on connected spaces, so $\gamma = 0$. Hence every twist on $SU(2)\times\cG$ is of the form $c\,[\overline V_{SU(2)}]\boxplus\alpha$, and its restriction to $U(1)\times\cG$ is $2c\boxplus\alpha$ (Notation~\ref{notation_twist_general}~(4)), which has no mixed anomaly; if its $U(1)$-part is $2\cdot\Utw$, then $c = 1$. Conversely, if $\tau$ has no mixed anomaly, then $\tau = \tau|_{U(1)}\boxplus\tau|_{\cG} = 2\boxplus\alpha$, which is the restriction of $1\boxplus\alpha$. Item (2) is Fact~\ref{fact_product_TMF}~(3). For (3), the decomposition \eqref{eq_mixed_character_decomposition} is unique and compatible with restrictions (Lemma~\ref{lem_mixed_character}), so the restriction of $\tau$ to $U(1)\times\cG'$, for a subgroup $\cG' \subset \cG$, has no mixed anomaly if and only if $\lambda_\tau|_{\cG'} = 1$.
\end{proof}

\begin{physint}\label{physint_lifting}
The $SU(2)$ R-symmetry of the small $\cN=4$ algebra contains $U(1)_R$, and its raising and lowering currents $J^\pm$ are the unit spectral-flow operators. A symmetry therefore commutes with $SU(2)$ if and only if it fixes the unit spectral-flow operator, that is, if and only if it has no mixed anomaly with $U(1)_R$ (Section~\ref{subsec_dual_physics}). Proposition~\ref{prop_lifting} is the counterpart of this statement in equivariant $\TMF$.
\end{physint}

By Proposition~\ref{prop_lifting}~(3), the $\cN=(4,1)$ stabilizers are detected in Sections~\ref{subsec_Gepner16} and \ref{subsec_general} by computing the character $\lambda_\tau$ on generators of the abelianization of $\cG$.

\subsection{The classes associated with the minimal models}\label{subsec_minimal_math}

We define the classes of the minimal models by an equivariant map of representation spheres.

\begin{defn}\label{def_minimal_math}
Let $L:= V_{U(1)}$ be the fundamental representation of $U(1)$. Consider the following map of pointed $U(1)$-spaces,
\ie \label{eq_minimal_sphere}
S^L \longrightarrow S^{L^{k+1}},
\fe
which is induced by $L \to L^{k+1}:= L^{\otimes_{\C}(k+1)}$ sending $v \mapsto v^{k+1}$, equivalently a map of $U(1)$-spectra $S^0 \to S^{L^{k+1} - L}$.
Applying $(\TMF \otimes -)^{U(1)}$ and composing with $\TMF \xrightarrow{\res} \TMF^{U(1)}$, we get the desired element
\ie \label{eq_minimal}
\langle k \rangle \in \pi_{0}\TMF^{U(1)_{\tw = k(k+2)}} = \pi_{2k(k+2)}\TJF_{k(k+2)}.
\fe
Equivalently, $\langle k \rangle = \chi(L^{k+1})/\chi(L)$ in terms of the equivariant Euler classes $\chi$.
\end{defn}

\begin{physint}\label{physint_minimal}\label{physclaim_minimal}
The class $\langle k\rangle$ corresponds to the $\cN=(2,2)$ minimal model $(k)$, regarded as an $\cN=(0,1)$ theory with its left-moving $U(1)_R$-symmetry, rescaled by $k+2$ so that all charges are integral. The minimal model is the infrared fixed point of the Landau--Ginzburg model with one chiral superfield $X$ and superpotential $W = X^{k+2}$ \cite{martinec1989algebraic, vafa1989catastrophes, witten1994landau}, on which the rescaled $U(1)$ acts with charge $1$ on $X$ and $k+1$ on $\partial W = (k+2)X^{k+1}$. A Landau--Ginzburg model on a vector space $V$, whose superpotential gradient is a proper equivariant map $V \to V'$, corresponds to the class of the induced map of one-point compactifications $S^V \to S^{V'}$ \cite{ando2012elliptic}. For $V = L$, $V' = L^{k+1}$ and the map $v \mapsto v^{k+1}$, this is the map \eqref{eq_minimal_sphere} defining $\langle k\rangle$. Consistently, the character of $\langle k\rangle = \chi(L^{k+1})/\chi(L)$ is
$\operatorname{Ell}_{(k)}(\tau, (k+2)z) = \theta_1(\tau, (k+1)z)/\theta_1(\tau, z)$,
the elliptic genus \eqref{eq:minimal-elliptic-genus} of the minimal model computed in the Landau--Ginzburg description \cite{witten1994landau, kawai1994elliptic}, in the rescaled variable. It is a Jacobi form of index $k(k+2)/2$ in $z$, matching the twist of $\langle k\rangle$ in \eqref{eq_minimal}.
\end{physint}

\subsection{The Gepner model $(1)^6 \sslash C_3$}\label{subsec_Gepner16}

In this subsection we carry out the program for the simplest K3 Gepner model, $(1)^6 \sslash C_3$, with complete proofs, admitting Facts A and B. The general case is outlined in Section~\ref{subsec_general}.

Throughout this subsection we work with the following data:
\ie \label{eq_data_16}
& T := U(1)^6, \qquad \Gamma := T \rtimes S_6, \qquad \varsigma \colon C_3 \hookrightarrow U(1) \xrightarrow{\ \diag\ } T, \\
& \overline T := T/\varsigma(C_3), \qquad G := \overline T \rtimes S_6,
\fe
where $S_6$ permutes the six factors of $T$, and $L_i$ denotes the fundamental character of the $i$-th factor, with first Chern class $x_i$. In the notation of Section~\ref{sec_Aut} we have $d_i = 3$, $K = 3$ and $\widehat c = 2$. Each circle factor of $T$ is the $3$-fold cover of the $U(1)_R$-symmetry of one minimal model $(1)$. For $(1)^6\sslash C_3$, the group $\StabGep^{\Ntwoone}$ is the full stabilizer (Section~\ref{subsec_symmetry_review}), and we write $\Stab^{\Ntwoone}$ for it throughout this subsection. The finite phase symmetry group and the full $\cN=(2,1)$ stabilizer are
\ie \label{eq_P_16}
P := C_3^{\times 6}/\varsigma(C_3) \ \subset\ \overline T, \qquad
\Stab^{\Ntwoone} = \widehat{C_3} \times \left( P \rtimes S_6 \right) \cong \widehat{C_3} \times \left( C_3^5 \rtimes S_6 \right),
\fe
as identified in Section~\ref{subsec_symmetry_review}; here $\varsigma(C_3) \subset C_3^{\times 6}$ is the diagonal, which we also denote by $\Delta := \varsigma(C_3)$. As in Section~\ref{sec_Aut}, we write $Q$ for the generator of the quantum symmetry $\widehat{C_3}$ and $e(n) = \prod_i e_i^{n_i}$ for the phase symmetries, with $S(n) = \sum_i n_i$; in the present coordinates, $e_i$ is the generator $\zeta_3$ of the $i$-th factor $C_3 \subset U(1)_i$.

The following construction summarizes the outcome of this subsection; its steps are carried out in Sections~\ref{subsubsec_16_pregauged}--\ref{subsubsec_16_dual} and its properties established in Sections~\ref{subsubsec_16_anomaly}--\ref{subsubsec_16_Nfourone}. Here $\mathcal A_3$ is the graph subgroup \eqref{eq:A3-definition-corrected}.

\begin{const}\label{const_Gepner16}\label{thm_Gepner16}\label{def_Gepner1_Ntwo}\label{def_Gepner1_Nfour}
    Let $\Stab^{\Ntwoone} = \widehat{C_3}\times(P\rtimes S_6)$ be the $\cN=(2,1)$ stabilizer \eqref{eq_P_16} of the Gepner model $(1)^6\sslash C_3$. We construct an element
    \ie \label{eq_const_16}
    \langle (1)^6\sslash C_3\rangle^{\Ntwoone} \in \pi_0\TMF^{[U(1)\times\Stab^{\Ntwoone}]_{\tw = \tw_{(2,1)}}}
    \fe
    as the image of the class $\langle 1\rangle \in \pi_0\TMF^{U(1)_{\tw=3}}$ of the minimal model $(1)$ (Definition~\ref{def_minimal_math}) under the composite
    \ie \label{eq_comp_16}
    \TMF^{U(1)_{\tw=3}} \xrightarrow{\ P_6\ } \TMF^{\Gamma_{\tw=\omega}} & \xrightarrow[\simeq]{\ D_{(1)^6}\ } \TMF^{[\widehat{C_3}\times G]_{\tw=\beta_\kappa+\overline\omega}} \\
    & \xrightarrow{\ \res_{\Phi_{(1)^6}}\ } \TMF^{[U(1)\times\Stab^{\Ntwoone}]_{\tw=\tw_{(2,1)}}}.
    \fe
    Here $P_6$ is the power operation of Fact~\ref{fact_power_operation} with the twist $\omega$ of Definition~\ref{def_pregauged_16}, $D_{(1)^6}$ is the duality of Fact~\ref{fact_gauging_duality} for the gauging of the diagonal $C_3$ (Corollary~\ref{cor_dual_16}), and the last map is the restriction along the embedding $\Phi_{(1)^6}$ of Definition~\ref{def_Phi_16}, with $\tw_{(2,1)} := \Phi_{(1)^6}^*(\beta_\kappa+\overline\omega)$. The element \eqref{eq_const_16} has the following properties.
    \begin{enumerate}
        \item Its restriction to the factor $U(1)$ is $\tr_{\varphi_3}\left(\langle 1\rangle^6\right) \in \pi_0\TMF^{U(1)_{\tw=2}} = \pi_4\TJF_2$, where $\langle 1\rangle^6 \in \pi_0\TMF^{U(1)_{\tw=18}}$ is the sixfold product of the class of the minimal model along the diagonal $U(1)$.
        \item The restriction of $\tw_{(2,1)}$ to $U(1)$ is $2\cdot\Utw$, and the mixed part of $\tw_{(2,1)}$ is $x\cdot\lambda$ with $\lambda(Q^a e(n)\pi) = \sgn(\pi)\,\zeta_3^{\,a-2S(n)}$. The maximal subgroup of $\Stab^{\Ntwoone}$ having no mixed anomaly with $U(1)$ is $\ker\lambda = \mathcal A_3\rtimes A_6$, cut out by $\sgn(\pi) = 1$ and $a + S(n) \equiv 0 \pmod 3$. The character $\lambda$ equals the action \eqref{eq:16-left-J-action-corrected} on the $\cN=4$ raising current, so
        $\ker\lambda = \Stab^{\Nfourone}$ (Proposition~\ref{prop_mixedanomaly_16}).
        \item By (2), the restriction of $\tw_{(2,1)}$ to $U(1)\times\Stab^{\Nfourone}$ is $2\boxplus\rho$ with $\rho := \tw_{(2,1)}|_{\Stab^{\Nfourone}}$. There is a unique element
        \ie
        \langle (1)^6\sslash C_3\rangle^{\Nfourone} \in \pi_0\TMF^{[SU(2)\times\Stab^{\Nfourone}]_{\tw = 1\boxplus\rho}}
        \fe
        whose restriction along $U(1)\times\Stab^{\Nfourone} \subset SU(2)\times\Stab^{\Nfourone}$ is the restriction of $\langle (1)^6\sslash C_3\rangle^{\Ntwoone}$. Its restriction to $SU(2)$ is the element of $\pi_0\TMF^{SU(2)_{\tw=1}}$ corresponding to the class of item~(1) under the equivalence of Fact~\ref{fact_product_TMF}~(2).
    \end{enumerate}
\end{const}

\begin{physint}\label{physint_16}
Each step of Construction~\ref{const_Gepner16} reflects a step of the construction of $(1)^6\sslash C_3$ in Section~\ref{subsec_Gepner_review}: $P_6$ is the tensor product of six copies of the minimal model $(1)$ with its permutation symmetry $S_6$; $D_{(1)^6}$ is the gauging of the diagonal $C_3$, which produces the quantum symmetry $\widehat{C_3}$ with its mixed anomaly $\beta_\kappa$; and the restriction along $\Phi_{(1)^6}$ records the symmetry group $\Stab^{\Ntwoone}$. Item (2) is the counterpart of the action \eqref{eq:16-left-J-action-corrected} on the $\cN=4$ raising current, and item (3) is the model regarded as an $\cN=(4,1)$ theory with the $SU(2)$ R-symmetry of its small $\cN=4$ algebra.
\end{physint}

The rest of this subsection proves Construction~\ref{const_Gepner16}; the proof is completed at the end of Section~\ref{subsubsec_16_Nfourone}.

\subsubsection{The pre-gauged class}\label{subsubsec_16_pregauged}

The construction of the $\cN=(2,1)$ class proceeds in three steps, mirroring the physics: the tensor product of six copies of $\langle 1 \rangle$ with its permutation symmetry, the gauging of the diagonal $C_3$, and the extraction of the dual symmetry. This subsubsection carries out the first step.

\begin{defn}\label{def_pregauged_16}
    Let $\omega \in [B\Gamma, P^4BO]$ be the twist represented by the virtual representation $V := \left( L^2 - L \right)^{\boxplus 6} = \bigoplus_{i=1}^{6} \left( L_i^2 - L_i \right)$ of $\Gamma$,
    the external sum of six copies of the representation $L^2 - L$ of $U(1)$, on which $S_6$ permutes the summands by the identity maps; this is the twist $3^{\boxplus 6}$ with the natural $S_6$-equivariant structure of Fact~\ref{fact_power_operation}. We define
    $g_{(1)^6} := P_6\left( \langle 1 \rangle \right) \in \pi_0 \TMF^{\Gamma_{\tw = \omega}}$, the image of $\langle 1 \rangle \in \pi_0 \TMF^{U(1)_{\tw = 3}}$ (Definition~\ref{def_minimal_math}) under the power operation of Fact~\ref{fact_power_operation}.
\end{defn}

In the bilinear-form description of Lemma~\ref{lem_torus_twist_descent}, the restriction of $\omega$ to $T$ is $q_B$ for the diagonal form $B = \mathrm{diag}(3, \ldots, 3)$ on the cocharacter lattice $\Z^6$ of $T$, i.e., the class $\sum_i 3 \frac{x_i^2}{2}$.

\subsubsection{Gauging the diagonal $C_3$ and descent of the twist}\label{subsubsec_16_descent}

To gauge the diagonal $C_3$, we use the central extension\label{lem_triv_16}
\ie \label{eq_ext_16}
1 \to C_3 \xrightarrow{\ \varsigma\ } \Gamma \xrightarrow{\ p\ } G \to 1,
\fe
and we need a twist $\overline\omega$ on $G$ with $p^*\overline\omega = \omega$, to serve as the spectator twist of Fact~\ref{fact_gauging_duality}. Such a descent is unique, by the following lemma, proved by Lyndon--Hochschild--Serre arguments.

\begin{lem}\label{lem_tw_injectivity}
    Let $1 \to H \to \Gamma \xrightarrow{\ p\ } G \to 1$ be an extension of compact Lie groups with $H$ finite abelian and central.
    \begin{enumerate}
        \item If $\Hom(\pi_0 G, \widehat H) = 0$, $H^3(BH;\Z) = 0$ and $\Hom(H, \Z/2) = 0$, then $p^* \colon \Tw(BG) \to \Tw(B\Gamma)$ is injective.
        \item For $H = C_K$ (so that $H^3(BH;\Z) = 0$ automatically): if $\tau, \tau' \in \Tw(BG)$ satisfy $p^*\tau = p^*\tau'$, then $w_2(\tau) - w_2(\tau')$ lies in the image of the transgression $d_2 \colon \Hom(C_K, \Z/2) \to H^2(BG;\Z/2)$, which is zero for $K$ odd; and if moreover $w_2(\tau) = w_2(\tau')$, then $\tau - \tau' = \iota\left\langle \kappa \cup \mu \right\rangle$ for some $\mu \in \Hom(\pi_0 G, \widehat{C_K})$, where $\kappa \in H^2(BG; \Z/K)$ is the extension class and $\langle - \cup - \rangle$ denotes the cup product followed by the Pontryagin pairing $C_K \otimes \widehat{C_K} \to \bT$ and the identification of $H^3(BG;\bT)$ with the torsion of $H^4(BG;\Z)$.
    \end{enumerate}
\end{lem}
\begin{proof}
    By \eqref{eq_Tw_exact} it suffices to control the two layers, which we do by the Lyndon--Hochschild--Serre spectral sequence of the extension, with constant coefficients since $H$ is central. On the $w_2$-layer, the kernel of the inflation is the image of the transgression $d_2$ out of $E_2^{0,1} = \Hom(H,\Z/2)$. On the $H^4$-layer, the kernel of the inflation is filled by the differentials out of $E_2^{2,1} = H^2(BG; H^1(BH;\Z)) = 0$, out of $E_3^{1,2} \subseteq H^1(BG; H^2(BH;\Z)) = \Hom(\pi_0G, \widehat H)$, and out of $E_4^{0,3} \subseteq H^3(BH;\Z)^G$; combined with the $w_2$-part and the injectivity of $\iota$, this gives (1). For (2), the differential out of $E_3^{1,2}$ is the cup product with the transgression of the canonical generator of $H^2(BC_K;\Z) \cong \widehat{C_K}$, which gives the classes $\langle \kappa \cup \mu \rangle$ up to sign.
\end{proof}

For \eqref{eq_ext_16} we have $\Hom(\pi_0G, \widehat{C_3}) = \Hom(S_6, C_3) = 0$, $H^3(BC_3;\Z) = 0$ and $\Hom(C_3, \Z/2) = 0$, so $p^*\colon \Tw(BG) \to \Tw(B\Gamma)$ is injective by Lemma~\ref{lem_tw_injectivity}~(1). The following lemma constructs the descent by an explicit representative, which the computations below use throughout.

\begin{lem}\label{lem_descent_16}
    Regard $\C^6$ as a representation $R$ of $\Gamma = T \rtimes S_6$, with $T = U(1)^6$ acting diagonally and $S_6$ by the permutation matrices, so that $\Gamma$ permutes the six weight lines $L_1, \ldots, L_6$ of $R$. Then $\Gamma$ permutes the lines $\prod_j L_j := L_1 \cdots L_6 \subset \Sym^6 R$, $L_i L_j^{-1} := L_i \otimes L_j^{\vee} \subset R \otimes R^{\vee}$ and $L_i^{3} := L_i^{\otimes 3} \subset \Sym^3 R$, and the central subgroup $\varsigma(C_3)$ acts trivially on all of them. Hence
    \ie \label{eq_W_16}
    W := \left( \prod_{j=1}^6 L_j \right)^{\oplus 2} \oplus \bigoplus_{i \neq j} L_i L_j^{-1} \ominus \bigoplus_{i=1}^6 L_i^{3} \ominus \underline{\C}^{\oplus 26},
    \fe
    where the middle sum runs over the $30$ ordered pairs $(i,j)$, is a virtual representation of $G = \Gamma/\varsigma(C_3)$ of dimension $0$. Set
    \ie \label{eq_def_omegabar_16}
    \overline\omega := [W] - \pr_{S_6}^*\left[ W|_{S_6} \right] \in \Tw(BG),
    \fe
    where $\pr_{S_6} \colon G \to S_6$ denotes the projection. Then $p^* \overline\omega = \omega$ in $\Tw(B\Gamma)$, so $\overline\omega$ is the unique descent of $\omega$. Moreover $\overline\omega|_{S_6} = 0$, and $\overline\omega|_{\overline T} = q_{\overline B}$ for the unique symmetric bilinear form $\overline B$ on the cocharacter lattice $N' = \Z^6 + \Z\cdot u$, $u := \frac13(1,\ldots,1)$, of $\overline T$ which restricts to $\mathrm{diag}(3,\ldots,3)$ in the standard basis $e_1, \ldots, e_6$ of $\Z^6$; in particular $\overline B(u,u) = 2$ and $\overline B(u, e_j) = 1$.
\end{lem}
\begin{proof}
    \emph{Restriction to the tori.} By Lemma~\ref{lem_torus_twist_descent}~(1), the class $\overline\omega|_{\overline T} = [W|_{\overline T}]$ is $q_{\overline B}$ for the sum of squares of the weights of $W|_{\overline T}$. These weights are $\sum_i f_i$ (twice), $f_i - f_j$ and $3f_i$, where $f_1, \ldots, f_6$ denote the coordinate characters of $T$, so that $\overline B = 2\,(\sum_i f_i)^{\otimes 2} + \sum_{i \neq j} (f_i - f_j)^{\otimes 2} - \sum_i (3f_i)^{\otimes 2}$.
    On $\Z^6 \subset N'$ this form has diagonal entries $2 + 10 - 9 = 3$ and vanishing off-diagonal entries ($2 - 2 = 0$), so it restricts to $\mathrm{diag}(3,\ldots,3)$, which determines $\overline B$ on $N'$ (Lemma~\ref{lem_torus_twist_descent}~(3)) and gives the stated values at $u$. Since $\Z^6$ is the cocharacter lattice of $T$, since $\mathrm{diag}(3,\ldots,3)$ is the form of $\omega|_T$, and since the correction term restricts trivially to $T$, the classes $p^*\overline\omega$ and $\omega$ agree on $T$; they also agree on $S_6$, where both vanish ($V|_{S_6} = \C[6] - \C[6]$, and the correction term removes $[W|_{S_6}]$).

    \emph{The mixed component.} The $w_2$-layers of $p^*\overline\omega$ and $\omega$ agree: $w_2$ is detected on $T$ and on $S_6$, since $H^1(BT;\Z/2) = 0$, and is given there by the diagonals of the forms modulo $2$. Hence $\delta := p^*\overline\omega - \omega = \iota(\gamma)$ for a class $\gamma \in H^4(B\Gamma;\Z)$ vanishing on $T$ and on $S_6$. In the Lyndon--Hochschild--Serre spectral sequence of $T \to \Gamma \to S_6$ the odd rows vanish, and the splitting $S_6 \to \Gamma$ makes $H^4(BS_6;\Z)$ a direct summand of $H^4(B\Gamma;\Z)$ detected on $S_6$; so $\gamma$ is determined by its class in $E^{2,2} = H^2(S_6; H^2(BT;\Z)) \cong H^2(S_5;\Z) \cong \Z/2$. The isomorphism is Shapiro's, implemented by restricting to $U(1)_1 \times S_5$ and taking the component $x \cdot H^2(BS_5;\Z)$; on the twist of a representation, that component is $x \cdot \sum_a a\, c_1(\det Y_a)$, the sum running over the $U(1)_1$-weight spaces $Y_a$ of the representation, regarded as $S_5$-representations (a line $L^a \boxtimes \ell$ contributes the mixed term $a\, x\, c_1(\ell)$). For $p^*\overline\omega$: the summands $\bigoplus_{j \neq 1} L_1L_j^{-1}$ at weight $1$ and $\bigoplus_{j \neq 1} L_jL_1^{-1}$ at weight $-1$ are permutation modules $\C[5]$ with determinant the sign character, and their two contributions cancel. The group $S_5$ acts trivially on every other summand of nonzero weight --- on $(\prod_j L_j)^{\oplus 2}$ at weight $1$ and $L_1^{3}$ at weight $3$, and likewise on the summands $L_1^2$, $L_1$ of $V$ --- while the correction term has weight $0$; these contribute nothing. Hence $\gamma = 0$, and $p^*\overline\omega = \omega$.

\end{proof}

By Lemma~\ref{lem_descent_16} and Fact~\ref{fact_res_transfer}~(2), we have the transfer
\ie \label{eq_transfer_16}
\tr_{p} \colon \TMF^{\Gamma_{\tw = \omega}} \to \TMF^{G_{\tw = \overline\omega}},
\fe
the mathematical counterpart of the gauging of the diagonal $C_3$.

\subsubsection{The dual symmetry and the $\cN=(2,1)$ class}\label{subsubsec_16_dual}

We now identify the dual symmetry, applying Fact~\ref{fact_gauging_duality} with $H = C_3$. It is this step that produces the quantum symmetry $\widehat{C_3}$, with its generator $Q$, together with its anomaly $\beta_\kappa$, as in Example~\ref{ex_dual_CK}; a transfer alone would produce neither.

\begin{cor}\label{cor_dual_16}\label{claim_dual_16}\label{lem_dual_group_16}
    The extension \eqref{eq_ext_16} is central: $\varsigma(C_3)$ lies in the abelian group $T$ and is fixed by the permutation action. Let $\kappa \in H^2(BG; \Z/3)$ be its extension class, and take the spectator twist $\xi := \overline\omega$ of Lemma~\ref{lem_descent_16}, so that $\omega = p^*\overline\omega$. Then Fact~\ref{fact_gauging_duality} yields the dual group $\Gamma^\vee = \widehat{C_3} \times G$ and an equivalence
    \ie \label{eq_Dall_16}
    D_{(1)^6} := D_{\kappa, \overline\omega} \colon \TMF^{\Gamma_{\tw = \omega}} \xrightarrow{\ \simeq\ } \TMF^{[\widehat{C_3} \times G]_{\tw = \beta_\kappa + \overline\omega}},
    \fe
    where $\beta_\kappa = \mathrm{Bock}\left( \hat a \cup \kappa \right)$, and we write $\beta_\kappa + \overline\omega$ for the twist $\iota\beta_\kappa + (p^\vee)^*\overline\omega$ of Fact~\ref{fact_gauging_duality}. It satisfies $\res_s \circ D_{(1)^6} = \tr_p$ for the splitting $s \colon G \to \widehat{C_3}\times G$ and the transfer \eqref{eq_transfer_16}, by \eqref{eq_transfer_duality}.
\end{cor}
\begin{proof}
    This is Fact~\ref{fact_gauging_duality} for the central extension \eqref{eq_ext_16} with $\xi = \overline\omega$, using $\omega = p^*\overline\omega$ (Lemma~\ref{lem_descent_16}).
\end{proof}

Finally we extract the symmetries of interest. Recall $\Stab^{\Ntwoone} = \widehat{C_3} \times (P \rtimes S_6)$ from \eqref{eq_P_16}.

\begin{defn}\label{def_Phi_16}
    Let $\Phi_{(1)^6} \colon U(1) \times \Stab^{\Ntwoone} \to \Gamma^\vee = \widehat{C_3} \times ( \overline T \rtimes S_6 )$ be the homomorphism which is: on the $U(1)$-factor, $z \mapsto [\diag(v)]$ for any $v$ with $v^3 = z$ (well defined since changing $v$ by an element of $C_3$ changes $\diag(v)$ by an element of $\varsigma(C_3)$); the identity on $\widehat{C_3}$ and on $S_6$; and the inclusion $P \subset \overline T$ on $P$.
\end{defn}

The twist entering Construction~\ref{const_Gepner16} is
\ie \label{eq_tw21_16}
\tw_{(2,1)} := \Phi_{(1)^6}^*\left( \beta_\kappa + \overline\omega \right) \in [B(U(1)\times\Stab^{\Ntwoone}), P^4BO].
\fe
This completes the construction of $\langle (1)^6 \sslash C_3 \rangle^{\Ntwoone}$ in Construction~\ref{const_Gepner16}; its physical interpretation is Physical interpretation~\ref{physint_16}.

\subsubsection{The mixed anomaly with the R-symmetry}\label{subsubsec_16_anomaly}

We now compute the mixed anomaly between $U(1)$ and $\Stab^{\Ntwoone}$ in the twist $\tw_{(2,1)}$ of \eqref{eq_tw21_16} (Definition~\ref{def_nomixedanomaly}). By Lemma~\ref{lem_mixed_character}, its mixed part is $x \cdot \lambda$ for a unique character $\lambda$ of $\Stab^{\Ntwoone}$, determined on generators of the abelianization, and we compute with the representative \eqref{eq_def_omegabar_16} of the unique descent $\overline\omega$ (Lemma~\ref{lem_descent_16}). We normalize the generator $Q$ of $\widehat{C_3} = \Hom(C_3, U(1))$ by $Q(\varsigma(\zeta_3)) = \zeta_3$, the tautological class $\hat a \in H^1(B\widehat{C_3}; \Z/3) = \Hom(\widehat{C_3}, \Z/3)$ by $\hat a(Q) = 1$, and we use the isomorphism $H^2(BA; \Z) \cong \Hom(A, U(1))$, $\mathrm{Bock}(c) \mapsto e^{2\pi i c/3}$, for a finite abelian group $A$.

\begin{lem}\label{lem_lambda_values_16}\label{lem_beta_16}\label{lem_abelian_16}\label{lem_transposition_16}
    The restrictions of $\tw_{(2,1)}$ are as follows.
    \begin{enumerate}
        \item[(Q)] On $U(1)\times\widehat{C_3}$: the restriction is $2\cdot\Utw \boxplus 0 + x \hat y$ with $\hat y := \mathrm{Bock}(\hat a)$; i.e., $\lambda(Q) = \zeta_3$.
        \item[($e_1$)] On $U(1)\times P$: the mixed part is $x\cdot\lambda_P$ with $\lambda_P(e(n)) = \zeta_3^{\,S(n)} = \zeta_3^{\,-2S(n)}$; in particular $\lambda(e_1) = \zeta_3$.
        \item[((12))] On $U(1)\times\langle(12)\rangle$: the mixed part is $x\cdot w$, where $w \in H^2(B\langle(12)\rangle; \Z) \cong \Z/2$ is the generator; i.e., $\lambda((12)) = -1$.
    \end{enumerate}
\end{lem}
\begin{proof}
    (Q) The class $\overline\omega$ is pulled back from $G$ and does not involve $\widehat{C_3}$, so it contributes no mixed term; its restriction to the diagonal $U(1)$ is $2\cdot\Utw$, since $\overline B(u,u) = \widehat c = 2$ on the diagonal cocharacter $u = \frac13(1,\ldots,1)$ (Lemma~\ref{lem_descent_16}). For $\beta_\kappa = \mathrm{Bock}(\hat a \cup \kappa)$: the restriction of the extension class $\kappa$ to the diagonal $U(1) = \diag(U(1))/C_3 \subset \overline T$ is the class of the extension $1 \to C_3 \to U(1) \xrightarrow{\varphi_3} U(1) \to 1$, namely the mod-$3$ reduction $\bar x$ of $x$; hence $\beta_\kappa| = \mathrm{Bock}(\hat a \cup \bar x) = \mathrm{Bock}(\hat a)\cup x = x\hat y$, using $\mathrm{Bock}(\bar x) = 0$ and the Leibniz rule --- this is Example~\ref{ex_dual_CK} with $K = 3$ and $n = 2$. Under the normalization above, $\hat y$ takes the value $e^{2\pi i \hat a(Q)/3} = \zeta_3$ on $Q$.

    ($e_1$) The class $\beta_\kappa$ restricts trivially (no $\widehat{C_3}$-component), and the restriction of $\overline\omega$ factors through $\overline T$ along $(z, [c]) \mapsto \upsilon(z)\,[c]$, where $\upsilon$ is the diagonal circle of cocharacter $u = \frac13(1,\ldots,1)$. Lemma~\ref{lem_torus_mixed}, applied to $\overline\omega|_{\overline T} = q_{\overline B}$, gives the mixed part $x\cdot\lambda_P$ with $\lambda_P(e(n)) = \exp\left( 2\pi i\, \overline B(u, \tfrac{n}{3}) \right) = \zeta_3^{\,S(n)}$, using $\overline B(u, e_j) = 1$ (Lemma~\ref{lem_descent_16}).

    ((12)) Again $\beta_\kappa$ restricts trivially, and we compute with $W$, restricted along $(z, \pi) \mapsto [\diag(v)]\cdot\pi$ with $v^3 = z$. The only summands contributing a mixed term are the swapped pair $\{L_1^3, L_2^3\}$, restricting to $L \boxtimes \C[C_2] = L \boxtimes (\underline\C \oplus \C_{\mathrm{sgn}})$: the line $L\boxtimes\C_{\mathrm{sgn}}$ has first Chern class $x + w$, of twist class $\frac{x^2}{2} + xw + \frac{w^2}{2}$, and enters $W$ with a minus sign, so the mixed part is $-xw = xw \bmod 2$. (The summands $(\prod_jL_j)^{\oplus 2}$ are $(12)$-fixed, the $L_iL_j^{-1}$ have $U(1)$-weight $0$, and the fixed $L_i^3$ and the correction term contribute no mixed term.)
\end{proof}

Combining, we obtain the full character, and with it the maximal non-anomalous subgroup.

\begin{prop}\label{prop_mixedanomaly_16}\label{lem_abelianization_16}\label{rem_sign_convention_16}
    \begin{enumerate}
        \item The mixed part of $\tw_{(2,1)}$ is $x \cdot \lambda$, where $\lambda \in \Hom(\Stab^{\Ntwoone}, U(1))$ is given by
        \ie \label{eq_lambda_16}
        \lambda\left( Q^a e(n) \pi \right) = \sgn(\pi)\, \zeta_3^{\,a - 2S(n)} = \sgn(\pi)\, \zeta_3^{\,a + S(n)}.
        \fe
        \item The unique maximal subgroup of $\Stab^{\Ntwoone}$ having no mixed anomaly with $U(1)$ is $\ker \lambda = \mathcal A_3 \rtimes A_6$, where $\mathcal A_3 = \{ Q^{2S(n)} e(n) \mid [e(n)] \in P \} \cong P$ is the graph \eqref{eq:A3-definition-corrected} of the homomorphism $e(n) \mapsto Q^{2S(n)}$. It satisfies $\ker\lambda \cap \widehat{C_3} = 1$ and $\ker\lambda \cap P = \ker\left( S \colon P \to C_3 \right) \cong C_3^4$.
        \item The character \eqref{eq_lambda_16} equals the scalar by which $Q^ae(n)\pi$ acts on the $\cN=4$ raising current $J^+$ in \eqref{eq:16-left-J-action-corrected}; hence $\ker\lambda = \mathcal A_3 \rtimes A_6 = \Stab^{\Nfourone}$ (Section~\ref{subsec_symmetry_review}, \eqref{eq:A3-definition-corrected}).
    \end{enumerate}
\end{prop}
\begin{proof}
    (1) By Lemma~\ref{lem_mixed_character}, the mixed part is $x\cdot\lambda$ for a unique character $\lambda$, determined by its values on generators of the abelianization; the abelianization of $\Stab^{\Ntwoone} = \widehat{C_3}\times(P\rtimes S_6)$ is $\widehat{C_3}\times C_3\times C_2$, generated by the images of $Q$, $e_1$ and $(12)$, since the $S_6$-coinvariants of $P$ are its quotient by the differences $e_i - e_j$, which span $\ker S \supset \Delta$, and hence equal $C_3$ via $S$. The values of Lemma~\ref{lem_lambda_values_16} assemble to \eqref{eq_lambda_16}.
    (2) By Lemma~\ref{lem_mixed_character}, $\ker\lambda$ is the unique maximal subgroup with no mixed anomaly; on it $\sgn(\pi) = 1$, since $-1$ is not a value of $\zeta_3^{\,\Z}$, and the condition becomes $a \equiv 2S(n) \bmod 3$, which is the displayed graph, with the displayed intersections.
    (3) Immediate from \eqref{eq_lambda_16} and \eqref{eq:16-left-J-action-corrected}: the two characters coincide, and the subgroup cut out by $\sgn(\pi) = 1$ and $a + S(n) \equiv 0 \pmod 3$ is $\mathcal A_3\rtimes A_6$ by \eqref{eq:A3-definition-corrected}.
\end{proof}

\subsubsection{The $\cN=(4,1)$ class}\label{subsubsec_16_Nfourone}

By Proposition~\ref{prop_mixedanomaly_16}, the restriction of $\tw_{(2,1)}$ to $U(1) \times \ker\lambda$ has no mixed part, and its $U(1)$-part is $2\cdot\Utw$ (Lemma~\ref{lem_lambda_values_16}). Hence this restriction is $2 \boxplus \rho$ with $\rho := \tw_{(2,1)}|_{\ker\lambda} \in [B\ker\lambda,\, P^4BO]$, and Proposition~\ref{prop_lifting}~(2), applied with $\cG = \ker\lambda = \Stab^{\Nfourone}$ and $\alpha = \rho$, provides the unique $SU(2)$-refinement of Construction~\ref{const_Gepner16}~(3).

The following identity is used in Physical interpretation~\ref{physint_Gepner}.

\begin{lem}\label{lem_shadow_identity_16}
    As weak Jacobi forms of weight $0$ and index $1$,
    \ie \label{eq_shadow_identity_16}
    \frac13 \sum_{a, b = 0}^{2} q^{a^2} y^{2a} \prod_{i=1}^6 \frac{\theta_1\!\left(\tau, \tfrac{2(z + a\tau + b)}{3}\right)}{\theta_1\!\left(\tau, \tfrac{z + a\tau + b}{3}\right)} = 2\,\phi_{0,1}(\tau, z),
    \fe
    where $q = e^{2\pi i \tau}$, $y = e^{2\pi i z}$, and $\phi_{0,1}$ is the standard weak Jacobi form of weight $0$ and index $1$.
\end{lem}
\begin{proof}
    The left-hand side is the Gepner orbifold sum \eqref{eq:Gepner-orbifold-elliptic-genus} for $\vec k = (1)^6$; by \eqref{eq:Gepner-Jacobi-modular} and \eqref{eq:Gepner-Jacobi-elliptic} with $n = \widehat c = 2$, and since its $q$-expansion involves only nonnegative integral powers of $q$ and integral powers of $y$, it is a weak Jacobi form of weight $0$ and index $1$; the space of such forms is one-dimensional, spanned by $\phi_{0,1}$ \cite[Theorem~9.3]{EichlerZagier}. It then suffices to compare one coefficient: the $q^0$-term of the left-hand side is $2y^{\pm 1} + 20$, twice that of $\phi_{0,1}$, by an elementary evaluation of the theta quotients at $q = 0$. (We have also verified \eqref{eq_shadow_identity_16} numerically through order $q^4$.)
\end{proof}

\begin{proof}[Proof of Construction~\ref{const_Gepner16}]
    The construction is carried out in Sections~\ref{subsubsec_16_pregauged}--\ref{subsubsec_16_dual}. For (1), the restriction of $\Phi_{(1)^6}$ to $U(1)$ is $s\circ\upsilon$, where $\upsilon \colon U(1) \to G$ is the diagonal circle $z \mapsto [\diag(v)]$ ($v^3 = z$) and $s$ is the splitting; hence \eqref{eq_transfer_duality} reduces the claim to computing $\res_\upsilon\tr_p P_6\langle1\rangle$. By Fact~\ref{fact_res_transfer}~(3), applied to the pullback square formed by $\diag(U(1)) \subset \Gamma$ and $\varphi_3$, this equals $\tr_{\varphi_3}\res_{\diag}P_6\langle1\rangle = \tr_{\varphi_3}(\langle1\rangle^6)$, since $P_6$ refines the external product. Item (2) is Proposition~\ref{prop_mixedanomaly_16}, with the $U(1)$-restriction computed in Lemma~\ref{lem_lambda_values_16}~(Q). Item (3) is Section~\ref{subsubsec_16_Nfourone}; its restriction to $SU(2)$ is computed by Fact~\ref{fact_product_TMF}~(2).
\end{proof}

\subsection{General Gepner models}\label{subsec_general}

We now treat an arbitrary Gepner model $(k_1)\cdots(k_M)\sslash C_K$. The argument is that of Section~\ref{subsec_Gepner16}, and we only state the results and outline the points which change: the diagonal circle is replaced by the \emph{weighted diagonal} $\diag_{\vec m}$, the descent of the twist is unique only up to an explicit shear, and the mixed character acquires the sign $\varepsilon(\pi)$ on permutations.

\begin{notation}[{Standing notations for Section~\ref{subsec_general}}]\label{notation_standing_main}\label{def_Phi_general}\label{lem_phase_cover}
    Fix positive integers $k_1, \ldots, k_M$, and let $d_i := k_i + 2$, $K := \operatorname{lcm}(d_1, \ldots, d_M)$, $m_i := K/d_i$ and $\widehat c := \sum_i k_i/d_i$. We assume $\widehat c \in \Z$ (see \eqref{eq:integrality}). We group the indices into level blocks $B_1 \sqcup \cdots \sqcup B_r$, with $M_j := |B_j|$, so that $\Pi_{\vec k} = \prod_j S_{M_j}$, and we write $k_{(j)}, d_{(j)}, m_{(j)}$ for the common values on $B_j$.
    \begin{itemize}
        \item Let $T := \prod_{i=1}^M U(1)_i$, where $U(1)_i$ is the $d_i$-fold cover of the $U(1)_R$-symmetry of the minimal model $(k_i)$, on which $\langle k_i \rangle \in \pi_0\TMF^{U(1)_{\tw = k_id_i}}$ lives (Definition~\ref{def_minimal_math}). Let $\Gamma := T \rtimes \Pi_{\vec k}$, with the twist $\omega_{\vec k}$ represented by $V_{\vec k} := \bigoplus_i (L_i^{k_i+1} - L_i)$, the blockwise external sum of the representations $L^{k_i+1} - L$ of $U(1)$, on which $\Pi_{\vec k}$ permutes the summands within each block by the identity maps (the structure of Fact~\ref{fact_power_operation}); on $T$ it is $q_B$ for $B = \mathrm{diag}(k_1d_1, \ldots, k_Md_M)$.
        \item Since $\gcd(m_1, \ldots, m_M) = 1$, the \emph{weighted diagonal} $\diag_{\vec m} \colon U(1) \to T$, $v \mapsto (v^{m_1}, \ldots, v^{m_M})$, is injective. The gauged subgroup is its restriction $\varsigma \colon C_K \to T$, $\zeta_K \mapsto (\zeta_{d_1}, \ldots, \zeta_{d_M})$, which is the diagonal subgroup \eqref{eq:diagonal-cyclic-group}.
        \item Let $\overline T := T/\varsigma(C_K)$, $G := \overline T \rtimes \Pi_{\vec k}$ and $p \colon \Gamma \to G$. The R-symmetry circle is the homomorphism $\upsilon \colon U(1) \to \overline T$, $z \mapsto [\diag_{\vec m}(v)]$ for any $v$ with $v^K = z$.
        \item The phase group is $P_{\vec k} := \left(\prod_i C_{d_i}\right)/\varsigma(C_K) \subset \overline T$, and the group of symmetries visible from the Gepner construction is $\StabGep^{\Ntwoone} = \widehat{C_K} \times (P_{\vec k} \rtimes \Pi_{\vec k})$ of \eqref{eq:Stab21-general}. Let $\Phi \colon U(1) \times \StabGep^{\Ntwoone} \to \widehat{C_K} \times G$ be $\upsilon$ on $U(1)$, the identity on $\widehat{C_K}$ and $\Pi_{\vec k}$, and the inclusion on $P_{\vec k}$.
        \item Let $\StabGep^{\cN=(\mathrm{Odake},1)} \subset \StabGep^{\Ntwoone}$ be the subgroup cut out by \eqref{eq:Stab-Odake-explicit}, that is, the subgroup of elements $Q^a e(n)\pi$ with $\varepsilon(\pi)\exp\left[2\pi i\left(\frac aK - 2\sum_i \frac{n_i}{d_i}\right)\right] = 1$, where $\varepsilon(\pi) := \sgn(\pi)^K$. If $\widehat c = 2$, we also write $\StabGep^{\Nfourone} := \StabGep^{\cN=(\mathrm{Odake},1)}$; the notation reflects \eqref{eq:Stab41-equals-Odake-K3}.
    \end{itemize}
    For uniform levels, $m_i = 1$ and $\diag_{\vec m}$ is the diagonal, which recovers the setting of Section~\ref{subsec_Gepner16}.
\end{notation}

The homomorphism $\Phi$ is injective, and $\Pi_{\vec k}$ fixes $\diag_{\vec m}(U(1))$ pointwise, since $m_i$ is constant on blocks; so $U(1)\times\StabGep^{\Ntwoone}$ is a subgroup of $\widehat{C_K}\times G$.

\paragraph{The descent of the twist.}\label{subsec_construction}

We gauge $\varsigma(C_K)$ through the central extension
\ie \label{eq_ext_general}
1 \to C_K \xrightarrow{\ \varsigma\ } \Gamma = T \rtimes \Pi_{\vec k} \xrightarrow{\ p_\varsigma\ } G = \overline T \rtimes \Pi_{\vec k} \to 1.
\fe
The preimage of $\upsilon(U(1))$ in $\Gamma$ is $\diag_{\vec m}(U(1))$, on which $p_\varsigma$ is $v \mapsto v^K$; so the pullback of \eqref{eq_ext_general} along $\upsilon$ is $1 \to C_K \to U(1) \xrightarrow{\varphi_K} U(1) \to 1$, with class the mod-$K$ reduction of $x$. The cocharacter lattice of $\overline T$ is $N' = \Z^M + \Z\cdot u$, where $u := \left(\frac{m_1}{K}, \ldots, \frac{m_M}{K}\right)$ is the cocharacter of $\upsilon$, and the form $B = \mathrm{diag}(k_id_i)$ satisfies
\ie \label{eq_B_integrality}
B(u, u) = \sum_{i=1}^M \frac{k_i}{d_i} = \widehat c, \qquad B(u, e_j) = k_j,
\fe
so $B$ is integral on $N'$ if and only if $\widehat c \in \Z$.

\begin{prop}\label{prop_descent_general}\label{claim_descent_twist}\label{lem_descent_twist}\label{rem_descent_ambiguity}\label{rem_descent_general}
    Let $(k_1)\cdots(k_M)\sslash C_K$ be a Gepner model with $\widehat c \in \Z$, and let $\kappa \in H^2(BG;\Z/K)$ be the class of \eqref{eq_ext_general}.
    \begin{enumerate}
        \item There is a class $\overline\omega_{\vec k} \in \Tw(BG)$ with $p_\varsigma^*\,\overline\omega_{\vec k} = \omega_{\vec k}$.
        \item Two such classes differ by $\iota\langle \kappa \cup \mu\rangle$ for some $\mu \in \Hom(\Pi_{\vec k}^{\mathrm{ab}}, \widehat{C_K})$. In particular, $\overline\omega_{\vec k}$ is unique if $K$ is odd.
        \item Let $K$ be even. Adding $\iota\langle \kappa \cup \mu\rangle$ to a class as in (1) does not change its restriction to $\overline T$, and multiplies by $\mu$ the mixed character on $\Pi_{\vec k}$ of its restriction along $\upsilon \times \mathrm{id} \colon U(1)\times\Pi_{\vec k} \to G$. Hence the classes as in (1) form a torsor over $\Hom(\Pi_{\vec k}^{\mathrm{ab}}, \widehat{C_K}) \cong (\Z/2)^{r'}$, where $r'$ is the number of blocks with $M_j \ge 2$, and exactly one of them has no mixed anomaly between $U(1)$ and $\Pi_{\vec k}$.
    \end{enumerate}
\end{prop}
\begin{proof}[Outline of proof]
    (1) The character $\Lambda := \prod_i L_i^{k_i}$ of $\Gamma$, trivial on $\Pi_{\vec k}$, is the determinant of $V_{\vec k}$, and it descends to $G$ since $\sum_i m_ik_i = K\widehat c$. Hence $\omega_{\vec k} - [\Lambda] = \iota(\gamma)$ is bosonic, and $\gamma$ is inflated from $G$ if and only if it vanishes on $\varsigma(C_K)$ and its image in $E_\infty^{2,2} \subseteq H^2(BG;\Z/K)$ of the Lyndon--Hochschild--Serre spectral sequence of \eqref{eq_ext_general} vanishes. This group is detected on $\overline T$ and on $\Pi_{\vec k}$. On $\overline T$ the image vanishes because $B$ is integral on $N'$ \eqref{eq_B_integrality} (Lemma~\ref{lem_torus_twist_descent}~(3)), and on the preimage $\varsigma(C_K)\times\Pi_{\vec k}$ of $\Pi_{\vec k}$ because $V_{\vec k}$ restricts there to the difference of a representation and its complex conjugate; this also gives the vanishing on $\varsigma(C_K)$.
    (2) By Lemma~\ref{lem_tw_injectivity}~(2), it suffices to exclude a difference in the $w_2$-layers coming from the transgression. Such a difference would restrict along $\upsilon$ to $x \bmod 2$, i.e.\ to an odd multiple of $\Utw$, whose pullback along $v \mapsto v^K$ is nonzero; this contradicts the equality of the two pullbacks on $\diag_{\vec m}(U(1))$. For $K$ odd, $\Hom(\Pi_{\vec k}^{\mathrm{ab}}, \widehat{C_K}) = 0$, since $\Pi_{\vec k}^{\mathrm{ab}}$ is an elementary abelian $2$-group; conversely, $\iota\langle\kappa\cup\mu\rangle$ pulls back to zero on $\Gamma$ for every $\mu$, since $p_\varsigma^*\kappa = 0$.
    (3) The homomorphism $\mu$ is trivial on $\overline T$. On $\upsilon(U(1)) \times \Pi_{\vec k}$, which is a subgroup since $\Pi_{\vec k}$ fixes $\upsilon(U(1))$ pointwise, the class $\kappa$ is the mod-$K$ reduction of $x$, so $\iota\langle\kappa\cup\mu\rangle$ restricts to $x \cdot \mu$, where $\mu$ is regarded as a character of $\Pi_{\vec k}$ through $\widehat{C_K} \subset U(1)$. Since every character of $\Pi_{\vec k}$ takes values in $\{\pm1\} \subset \widehat{C_K}$, the classes in (1) realize each character of $\Pi_{\vec k}$ as their mixed character exactly once.
\end{proof}

From now on, $\overline\omega_{\vec k}$ denotes the unique descent if $K$ is odd, and the descent without mixed anomaly between $U(1)$ and $\Pi_{\vec k}$ of Proposition~\ref{prop_descent_general}~(3) if $K$ is even. The latter is the counterpart of the choice in Section~\ref{subsec_symmetry_review} of the lift of $\Pi_{\vec k}$ fixing $X$: a change of lift there replaces $\pi$ by $\mu(\pi)\pi$ for some $\mu \in \Hom(\Pi_{\vec k}^{\mathrm{ab}}, \widehat{C_K})$, block by block, and this is induced by the automorphism $(\chi, g) \mapsto (\chi\mu(g), g)$ of $\widehat{C_K}\times G$, which pulls back $\beta_\kappa + \overline\omega_{\vec k}$ to $\beta_\kappa + \overline\omega_{\vec k} + \iota\langle\kappa\cup\mu\rangle$.

\paragraph{The construction for general levels.}\label{subsec_anomaly_general}\label{subsec_Nfourone}\label{subsubsec_Nfourone_K3}

\begin{const}\label{const_Gepner_general}\label{thm_Gepner_general}\label{ansatz_mixed_character}\label{prop_maximal_nonmixed_general}\label{def_Gepner_general_Ntwoone}\label{def_Gepner_general_Nfourone}\label{prop_physical_descent}\label{cor_dual_general}\label{claim_dual_general}\label{cor_Dall_general}\label{lem_abelian_anomaly}\label{lem_beta_general}\label{lem_transposition_anomaly}
    Let $(k_1)\cdots(k_M)\sslash C_K$ be a Gepner model with $\widehat c \in \Z$, in Notation~\ref{notation_standing_main}, with the class $\overline\omega_{\vec k}$ fixed above. We construct an element $\langle (k_1)\cdots(k_M)\sslash C_K\rangle^{\Ntwoone}$ of $\pi_0\TMF^{[U(1)\times\StabGep^{\Ntwoone}]_{\tw=\tw_{(2,1)}}}$ as the image of $(\langle k_1\rangle, \ldots, \langle k_M\rangle)$ along the top row of the diagram of Construction~A, with $\tw_{(2,1)} := \Phi^*(\beta_\kappa+\overline\omega_{\vec k})$. The first map applies the power operations of Fact~\ref{fact_power_operation} blockwise. The second is the duality of Fact~\ref{fact_gauging_duality} for the gauging of $\varsigma(C_K)$, with the spectator twist $\overline\omega_{\vec k}$. The element has the following properties.
    \begin{enumerate}
        \item Its restriction to $U(1)$ is $\tr_{\varphi_K}\res_{\diag_{\vec m}}\left(\langle k_1\rangle\boxtimes\cdots\boxtimes\langle k_M\rangle\right) \in \pi_{2\widehat c}\TJF_{\widehat c}$.
        \item The restriction of $\tw_{(2,1)}$ to $U(1)$ is $\widehat c\cdot\Utw$, and the mixed part of $\tw_{(2,1)}$ is $x\cdot\lambda$ for the character $\lambda$ of $\StabGep^{\Ntwoone}$ given by
        \ie \label{eq_ansatz_lambda}
        \lambda\left( Q^a e(n) \pi \right) = \varepsilon(\pi) \exp\left[ 2\pi i \left( \frac{a}{K} - 2\sum_{i=1}^M \frac{n_i}{d_i} \right) \right], \qquad \varepsilon(\pi) = \sgn(\pi)^K.
        \fe
        The unique maximal subgroup of $\StabGep^{\Ntwoone}$ having no mixed anomaly with $U(1)$ is $\ker\lambda = \StabGep^{\cN=(\mathrm{Odake},1)}$.
        \item If $\widehat c = 2$, the restriction of the class to $U(1)\times\StabGep^{\Nfourone}$ lifts uniquely to the element $\langle (k_1)\cdots(k_M)\sslash C_K\rangle^{\Nfourone}$ of Theorem~B~(2).
    \end{enumerate}
\end{const}
\begin{proof}[Outline of proof]
    The steps are those of Section~\ref{subsec_Gepner16}. The pre-gauged class is $\boxtimes_{j} P_{M_j}(\langle k_{(j)}\rangle)$, using Fact~\ref{fact_product_TMF}~(1) over the blocks, and Fact~\ref{fact_gauging_duality} applies to the central extension \eqref{eq_ext_general} with the spectator twist $\overline\omega_{\vec k}$.

    For (1), the argument of Construction~\ref{const_Gepner16}~(1) applies with the diagonal replaced by $\diag_{\vec m}(U(1))$, the preimage of $\upsilon(U(1))$; the twist restricts there to $K^2\widehat c\cdot\Utw$ by \eqref{eq_B_integrality}.

    For (2), the character $\lambda$ is determined by its values on $Q$, on the $e_j$ and on the transpositions within blocks, which are computed as in Lemma~\ref{lem_lambda_values_16}. Since $\kappa$ restricts along $\upsilon$ to $x \bmod K$, Example~\ref{ex_dual_CK} gives $\lambda(Q) = \zeta_K$. Lemma~\ref{lem_torus_mixed} and \eqref{eq_B_integrality} give $\lambda(e_j) = \exp\left(2\pi i\, B(u, e_j/d_j)\right) = \zeta_{d_j}^{-2}$. Let $t$ be a transposition in a block of level $k$, and $m = K/(k+2)$. The class $\beta_\kappa$ restricts trivially to $U(1)\times\langle t\rangle$, so the mixed coefficient $b \in \Z/2$ of $\tw_{(2,1)}$ there is that of $\overline\omega_{\vec k}$ on $\upsilon(U(1))\times\langle t\rangle$. Its pullback to the preimage $\diag_{\vec m}(U(1))\times\langle t\rangle$ in $\Gamma$, along $v \mapsto v^K$, is $Kb$; this is the mixed coefficient of $\omega_{\vec k}$, to which only the exchanged pair $L^{m(k+1)} - L^{m}$ contributes, by $mk$. Hence $Kb \equiv mk \equiv K \pmod 2$. For $K$ odd this gives $b = 1$, that is, $\lambda(t) = -1$. For $K$ even it is no condition, and $\lambda(t) = 1$ by the choice of $\overline\omega_{\vec k}$. In both cases $\lambda = \sgn^K$ on $\Pi_{\vec k}$; this is the counterpart of the computation of $\varepsilon$ in Section~\ref{subsec_symmetry_review}. These values are those of \eqref{eq:Stab-Odake-explicit}, and the maximality of $\ker\lambda$ is Proposition~\ref{prop_lifting}~(3).
    
    Item (3) is Proposition~\ref{prop_lifting}~(2), applied with $\cG = \StabGep^{\Nfourone}$.
\end{proof}

\begin{ex}[{The case $(2)^4\sslash C_4$}]\label{ex_Gepner2}\label{def_Gepner2_Ntwo}\label{def_Gepner2_Nfour}\label{rem_Gepner2_beta}
    For $\vec k = (2,2,2,2)$ the data are:
    \begin{center}
    \begin{tabular}{cccc|ccc}
    $K$ & $m_i$ & $k_id_i$ & $\widehat c$ & $P_{\vec k}$ & $\StabGep^{\Ntwoone}$ & $\ker\lambda$ \\
    \hline
    $4$ & $1$ & $8$ & $2$ & $C_4^4/C_4 \cong C_4^3$ & $\widehat{C_4}\times(C_4^3\rtimes S_4)$ & $\{Q^{2S(n)}e(n)\}\rtimes S_4 \cong C_4^3 \rtimes S_4$
    \end{tabular}
    \end{center}
    Here $K = 4$ is even, and $\overline\omega_{\vec k}$ is one of the two descents, the one for which $\lambda$ is trivial on $S_4$; so $\varepsilon = \sgn^K \equiv 1$, $\ker\lambda$ contains all of $S_4$, and its abelian part is the graph of $e(n) \mapsto Q^{2S(n)}$, the group $\mathcal A_4$ of \eqref{eq:A4-definition-corrected}; by the table of Section~\ref{subsec_symmetry_review}, $\ker\lambda$ and $\StabGep^{\Ntwoone}$ are the full stabilizers $\Stab^{\Nfourone}$ and $\Stab^{\Ntwoone}$. The mixed term $x\cdot\lambda$ of $\tw_{(2,1)}$ is nonzero, since $\lambda(Q) = i$.
\end{ex}

The classes of this section have the following physical interpretation.

\begin{physint}\label{physint_Gepner}\label{physclaim_dictionary}\label{physclaim_16}\label{physclaim_16_Nfour}\label{physclaim_realization_general}\label{physclaim_realization_Nfour}\label{physclaim_realization_Nfour_product}
The class of Construction~\ref{const_Gepner_general} corresponds to the Gepner model $(k_1)\cdots(k_M)\sslash C_K$, regarded as an $\cN=(0,1)$ theory with symmetry $U(1)\times\StabGep^{\Ntwoone}$, where $U(1)$ is the left-moving $U(1)_R$-symmetry, whose charges are integral after the gauging. Each step is the counterpart of a step of the Gepner construction: the power operations realize the tensor product of the minimal models with the permutations of equal-level factors, and the duality $D$ realizes the gauging of the diagonal $C_K$ together with the quantum symmetry, whose anomaly is $\beta_\kappa$ \eqref{eq_dual_anomaly_physics}. The restriction to $U(1)$ corresponds to the Gepner elliptic genus \eqref{eq:Gepner-orbifold-elliptic-genus}; for $(1)^6\sslash C_3$ this is the K3 elliptic genus $2\phi_{0,1}$ (Lemma~\ref{lem_shadow_identity_16}). The character $\lambda$ is the action of $\StabGep^{\Ntwoone}$ on the unit spectral-flow operator \eqref{eq:Stab-Odake-explicit}, i.e.\ the mixed anomaly with $U(1)_R$ (Section~\ref{subsec_dual_physics}). For $\widehat c = 2$, the $\cN=(4,1)$ class corresponds to the same model regarded with the $SU(2)$ R-symmetry of its left-moving small $\cN=4$ algebra and the symmetry group $\ker\lambda$, the stabilizer of that algebra.
\end{physint}

\section{Conclusion}\label{sec_conclusion}
We have explained the counterpart, in twisted equivariant $\TMF$, of the dual symmetry produced by gauging a finite abelian symmetry, and used it to realize the symmetries of Gepner models. The quantum symmetry and its anomaly are not seen by the transfer, which realizes the gauging; they are reached through the duality (Construction~A). The passage from $\cN=(2,1)$ to $\cN=(4,1)$ supersymmetry becomes a lifting problem in equivariant $\TMF$, whose only obstruction is the mixed anomaly with $U(1)$, and the maximal subgroup without this anomaly is the stabilizer of the Odake algebra (Theorem~B).

The constructions are conditional on three inputs from ongoing work (Facts~\ref{fact_res_transfer}, \ref{fact_power_operation} and \ref{fact_gauging_duality}), and only the case $\kappa' = 0$ of the duality of \cite{gepner-yamashita-dual} is used. In general, both sides of a dual pair carry a nontrivial extension and a nontrivial anomaly (Remark~\ref{rem_status_assumptions}), and it would be interesting to find field theories realizing such pairs.

\section*{Acknowledgements}
Part of this work was done while MY was visiting the California Institute of Technology as a Taussky--Todd Distinguished Scholar in Mathematics, in September and October 2026. 

\paragraph{Use of AI tools}
The ideas and results of this paper are due to the authors. The AI system Claude (Anthropic) was used for assistance in writing, and in some computations and details of proofs. The authors have verified all of the content and take full responsibility for it.

\paragraph{Funding information}
The work of MY at Perimeter Institute is supported in part by the Government of Canada through the Department of Innovation, Science and Economic Development and by the Province of Ontario through the Ministry of Colleges and Universities. She is also supported by Grant-in-Aid for JSPS KAKENHI Grant Number 20K14307, JST CREST program JPMJCR18T6, and the Simons Collaborations on Global Categorical Symmetries. Her work was performed in part at the Fundamental Quantum Science Program (FQSP) of TRIP Headquarters, RIKEN.
HO is supported in part by the U.S. Department of Energy, Office of Science, Office of High Energy Physics, under Award Number DE-SC0011632,
the Simons Investigator Award (MP-SIP-00005259), and
JSPS Grants-in-Aid for Scientific Research 23K03379. 
His work was performed in part at Pioneering Science Promotion Division of RIKEN and at the Aspen Center for Physics, which is supported by NSF grant PHY-1607611.

\bibliography{ref}

\begin{thebibliography}{10}
\providecommand{\url}[1]{\texttt{#1}}
\providecommand{\urlprefix}{URL }
\expandafter\ifx\csname urlstyle\endcsname\relax
  \providecommand{\doi}[1]{doi:\discretionary{}{}{}#1}\else
  \providecommand{\doi}{doi:\discretionary{}{}{}\begingroup
  \urlstyle{rm}\Url}\fi
\providecommand{\eprint}[2][]{\url{#2}}

\bibitem{gepner-yamashita-dual}
D.~Gepner and M.~Yamashita,
\newblock \emph{Dual symmetries in {TMF}},
\newblock In preparation (2026).

\bibitem{stolz2011supersymmetric}
S.~Stolz and P.~Teichner,
\newblock \emph{Supersymmetric field theories and generalized cohomology},
\newblock In \emph{Mathematical Foundations of Quantum Field Theory and
  Perturbative String Theory}, vol.~83 of \emph{Proceedings of Symposia in Pure
  Mathematics}, pp. 279--340. American Mathematical Society,
\newblock \doi{10.1090/pspum/083/2742432} (2011), \eprint{1108.0189}.

\bibitem{gaiotto2019holomorphic}
D.~Gaiotto and T.~Johnson-Freyd,
\newblock \emph{Holomorphic {SCFT}s with small index},
\newblock Canadian Journal of Mathematics \textbf{74}(2), 573 (2022),
\newblock \doi{10.4153/S0008414X2100002X},
\newblock \eprint{1811.00589}.

\bibitem{johnson2020topological}
T.~Johnson-Freyd,
\newblock \emph{Topological {M}athieu moonshine} (2020), \eprint{2006.02922}.

\bibitem{lin2024topological}
Y.-H. Lin and M.~Yamashita,
\newblock \emph{Topological elliptic genera {I}--the mathematical foundation}
  (2024), \eprint{2412.02298}.

\bibitem{vafa1989quantum}
C.~Vafa,
\newblock \emph{Quantum symmetries of string vacua},
\newblock Modern Physics Letters A \textbf{4}, 1615 (1989),
\newblock \doi{10.1142/S0217732389001842}.

\bibitem{dijkgraaf1989operator}
R.~Dijkgraaf, C.~Vafa, E.~Verlinde and H.~Verlinde,
\newblock \emph{The operator algebra of orbifold models},
\newblock Communications in Mathematical Physics \textbf{123}, 485 (1989),
\newblock \doi{10.1007/BF01238812}.

\bibitem{bhardwaj2018finite}
L.~Bhardwaj and Y.~Tachikawa,
\newblock \emph{On finite symmetries and their gauging in two dimensions},
\newblock Journal of High Energy Physics \textbf{2018}(3), 189 (2018),
\newblock \doi{10.1007/JHEP03(2018)189}.

\bibitem{tachikawa2020gauging}
Y.~Tachikawa,
\newblock \emph{On gauging finite subgroups},
\newblock SciPost Physics \textbf{8}(1), 015 (2020),
\newblock \doi{10.21468/SciPostPhys.8.1.015}.

\bibitem{bouwknegt2004tduality}
P.~Bouwknegt, J.~Evslin and V.~Mathai,
\newblock \emph{T-duality: topology change from {$H$}-flux},
\newblock Communications in Mathematical Physics \textbf{249}, 383 (2004),
\newblock \doi{10.1007/s00220-004-1115-6},
\newblock \eprint{hep-th/0306062}.

\bibitem{bunke2005topology}
U.~Bunke and T.~Schick,
\newblock \emph{On the topology of {T}-duality},
\newblock Reviews in Mathematical Physics \textbf{17}, 77 (2005),
\newblock \doi{10.1142/S0129055X05002315},
\newblock \eprint{math/0405132}.

\bibitem{naidu2007categorical}
D.~Naidu,
\newblock \emph{Categorical {M}orita equivalence for group-theoretical
  categories},
\newblock Communications in Algebra \textbf{35}, 3544 (2007),
\newblock \doi{10.1080/00927870701511996},
\newblock \eprint{math/0605530}.

\bibitem{Uri17}
B.~Uribe,
\newblock \emph{On the classification of pointed fusion categories up to weak
  {M}orita equivalence},
\newblock Pacific Journal of Mathematics \textbf{290}(2), 437 (2017),
\newblock \doi{10.2140/pjm.2017.290.437}.

\bibitem{gepner1987exactly}
D.~Gepner,
\newblock \emph{Exactly solvable string compactifications on manifolds of
  {$SU(N)$} holonomy},
\newblock Physics Letters B \textbf{199}, 380 (1987),
\newblock \doi{10.1016/0370-2693(87)90938-5}.

\bibitem{gepner1988spacetime}
D.~Gepner,
\newblock \emph{Space-time supersymmetry in compactified string theory and
  superconformal models},
\newblock Nuclear Physics B \textbf{296}(4), 757 (1988),
\newblock \doi{10.1016/0550-3213(88)90397-5}.

\bibitem{gaberdiel2011symmetries}
M.~R. Gaberdiel, S.~Hohenegger and R.~Volpato,
\newblock \emph{Symmetries of {K3} sigma models},
\newblock Communications in Number Theory and Physics \textbf{6}(1), 1 (2012),
\newblock \doi{10.4310/CNTP.2012.v6.n1.a1},
\newblock \eprint{1106.4315}.

\bibitem{gepner-gregoric-strict}
D.~Gepner and R.~Gregoric,
\newblock \emph{Strict symmetric powers},
\newblock In preparation (2026).

\bibitem{kapustin2015fermionic}
A.~Kapustin, R.~Thorngren, A.~Turzillo and Z.~Wang,
\newblock \emph{Fermionic symmetry protected topological phases and
  cobordisms},
\newblock Journal of High Energy Physics \textbf{2015}(12), 052 (2015),
\newblock \doi{10.1007/JHEP12(2015)052},
\newblock \eprint{1406.7329}.

\bibitem{gaiotto2015generalized}
D.~Gaiotto, A.~Kapustin, N.~Seiberg and B.~Willett,
\newblock \emph{Generalized global symmetries},
\newblock Journal of High Energy Physics \textbf{02}, 172 (2015),
\newblock \doi{10.1007/JHEP02(2015)172},
\newblock \eprint{1412.5148}.

\bibitem{fuchs2002tft}
J.~Fuchs, I.~Runkel and C.~Schweigert,
\newblock \emph{{TFT} construction of {RCFT} correlators {I}: partition
  functions},
\newblock Nuclear Physics B \textbf{646}, 353 (2002),
\newblock \doi{10.1016/S0550-3213(02)00744-7},
\newblock \eprint{hep-th/0204148}.

\bibitem{frohlich2010defect}
J.~Fr{\"o}hlich, J.~Fuchs, I.~Runkel and C.~Schweigert,
\newblock \emph{Defect lines, dualities, and generalised orbifolds},
\newblock Proceedings of the XVI International Congress on Mathematical
  Physics, Prague (2009), \eprint{0909.5013}.

\bibitem{muger2003subfactors}
M.~M{\"u}ger,
\newblock \emph{From subfactors to categories and topology {I}: {F}robenius
  algebras in and {M}orita equivalence of tensor categories},
\newblock Journal of Pure and Applied Algebra \textbf{180}, 81 (2003),
\newblock \doi{10.1016/S0022-4049(02)00247-5},
\newblock \eprint{math/0111204}.

\bibitem{ostrik2003module}
V.~Ostrik,
\newblock \emph{Module categories, weak {H}opf algebras and modular
  invariants},
\newblock Transformation Groups \textbf{8}, 177 (2003),
\newblock \doi{10.1007/s00031-003-0515-6},
\newblock \eprint{math/0111139}.

\bibitem{freed2021reflection}
D.~S. Freed and M.~J. Hopkins,
\newblock \emph{Reflection positivity and invertible topological phases},
\newblock Geometry \& Topology \textbf{25}, 1165 (2021),
\newblock \doi{10.2140/gt.2021.25.1165},
\newblock \eprint{1604.06527}.

\bibitem{tachikawa2023topological}
Y.~Tachikawa and M.~Yamashita,
\newblock \emph{Topological modular forms and the absence of all heterotic
  global anomalies},
\newblock Communications in Mathematical Physics \textbf{402}, 1585 (2023),
\newblock \doi{10.1007/s00220-023-04761-2},
\newblock \eprint{2108.13542}.

\bibitem{bauer2025topological}
T.~Bauer and L.~Meier,
\newblock \emph{Topological {J}acobi forms} (2025), \eprint{2508.08010}.

\bibitem{kawai1994elliptic}
T.~Kawai, Y.~Yamada and S.-K. Yang,
\newblock \emph{Elliptic genera and {$N=2$} superconformal field theory},
\newblock Nuclear Physics B \textbf{414}, 191 (1994),
\newblock \doi{10.1016/0550-3213(94)90428-6},
\newblock \eprint{hep-th/9306096}.

\bibitem{EichlerZagier}
M.~Eichler and D.~Zagier,
\newblock \emph{The theory of {J}acobi forms}, vol.~55 of \emph{Progress in
  Mathematics},
\newblock Birkh\"auser,
\newblock \doi{10.1007/978-1-4684-9162-3} (1985).

\bibitem{vafa1989string}
C.~Vafa,
\newblock \emph{String vacua and orbifoldized {L}andau--{G}inzburg models},
\newblock Modern Physics Letters A \textbf{4}, 1169 (1989),
\newblock \doi{10.1142/S0217732389001350}.

\bibitem{witten1994landau}
E.~Witten,
\newblock \emph{On the {L}andau--{G}inzburg description of {$N=2$} minimal
  models},
\newblock International Journal of Modern Physics A \textbf{9}, 4783 (1994),
\newblock \doi{10.1142/S0217751X9400193X},
\newblock \eprint{hep-th/9304026}.

\bibitem{odake1989extension}
S.~Odake,
\newblock \emph{Extension of {$N=2$} superconformal algebra and {C}alabi--{Y}au
  compactification},
\newblock Modern Physics Letters A \textbf{4}, 557 (1989),
\newblock \doi{10.1142/S021773238900068X}.

\bibitem{eguchi1989superconformal}
T.~Eguchi, H.~Ooguri, A.~Taormina and S.-K. Yang,
\newblock \emph{Superconformal algebras and string compactification on
  manifolds with {$SU(n)$} holonomy},
\newblock Nuclear Physics B \textbf{315}, 193 (1989),
\newblock \doi{10.1016/0550-3213(89)90454-9}.

\bibitem{Angius:2025ium}
R.~Angius, S.~Giaccari, S.~M. Harrison and R.~Volpato,
\newblock \emph{{Non-invertible defects from the Conway SCFT to K3 sigma
  models. Part II. Duality and Fibonacci defects}},
\newblock JHEP \textbf{06}, 078 (2026),
\newblock \doi{10.1007/JHEP06(2026)078},
\newblock \eprint{2512.19640}.

\bibitem{gepner-meier-integral}
D.~Gepner and L.~Meier,
\newblock \emph{Equivariant elliptic cohomology with integral coefficients},
\newblock In preparation.

\bibitem{martinec1989algebraic}
E.~J. Martinec,
\newblock \emph{Algebraic geometry and effective {L}agrangians},
\newblock Physics Letters B \textbf{217}, 431 (1989),
\newblock \doi{10.1016/0370-2693(89)90074-9}.

\bibitem{vafa1989catastrophes}
C.~Vafa and N.~Warner,
\newblock \emph{Catastrophes and the classification of conformal theories},
\newblock Physics Letters B \textbf{218}, 51 (1989),
\newblock \doi{10.1016/0370-2693(89)90473-5}.

\bibitem{ando2012elliptic}
M.~Ando and E.~Sharpe,
\newblock \emph{Elliptic genera of {L}andau--{G}inzburg models over nontrivial
  spaces},
\newblock Advances in Theoretical and Mathematical Physics \textbf{16}(4), 1087
  (2012),
\newblock \doi{10.4310/ATMP.2012.v16.n4.a1},
\newblock \eprint{0905.1285}.

\end{thebibliography}

\end{document}